\pdfoutput=1
\documentclass[journal,a4paper]{IEEEtran}

\usepackage[utf8]{inputenc}
\usepackage[T1]{fontenc}
\usepackage{amsmath,amssymb}
\usepackage{graphicx}
\graphicspath{{./figures/}}
\usepackage[caption=false,font=footnotesize,justification=centering,labelformat=simple]{subfig}

\usepackage{booktabs}
\usepackage{algorithm}
\usepackage{algpseudocode}
\usepackage{tikz}
\usepackage{xcolor}
\usepackage{url}
\usepackage[colorlinks=true, citecolor=blue, linkcolor=blue, urlcolor=blue]{hyperref}
\newlength{\algindlen}
\algrenewcommand\algorithmicindent{\algindlen}
\algrenewcommand\alglinenumber[1]{\footnotesize\makebox[1.35em][r]{#1:}}
\newcommand{\algm}[1]{\tikz[remember picture,overlay]\coordinate (#1);}
\newcommand{\algvline}[2]{%
  \tikz[remember picture,overlay]\draw[black!45, line width=0.55pt]
    ([xshift=2.6pt,yshift=-2.2pt]#1) -- ([xshift=2.6pt,yshift=5.5pt]#1 |- #2);%
}
\algblockdefx[ForV]{ForV}{EndForV}[3]{\algm{#1s}\textbf{for}~\parbox[t]{\dimexpr\linewidth-#2\algindlen-1.8em\relax}{\raggedright #3~\textbf{do}}}[1]{\algm{#1e}\textbf{end for}\algvline{#1s}{#1e}}
\algblockdefx[IfV]{IfV}{EndIfV}[3]{\algm{#1s}\textbf{if}~\parbox[t]{\dimexpr\linewidth-#2\algindlen-1.3em\relax}{\raggedright #3~\textbf{then}}}[1]{\algm{#1e}\textbf{end if}\algvline{#1s}{#1e}}
\newcommand{\algbox}[2]{\parbox[t]{\dimexpr\linewidth-#1\algindlen-0.3em\relax}{\raggedright #2}}

\DeclareMathOperator*{\argmax}{arg\,max}
\title{WeTracker: Online Contrastive Feature Adaptation and Probabilistic Association for Inland Multi-Target Marine Radar Tracking}

\author{Yi~Zhou and Shuai~Sun%
\thanks{Yi~Zhou is with the Department of Electronic Information Engineering, Dalian Maritime University, Dalian 116026, China (e-mail: yi.zhou@dlmu.edu.cn).}%
\thanks{Shuai~Sun is with the Navigation College, Dalian Maritime University, Dalian 116026, China (e-mail: shuai.sun@dlmu.edu.cn).}%
\thanks{This work has been submitted to the IEEE for possible publication.}}

\begin{document}
\maketitle

\begin{abstract}
Multi-target tracking in inland marine radar is challenged by weak-target echo fluctuations, shoreline clutter, bridge multipath interference, and close-range vessel overtaking. Recently, pretrained vision-language models (VLMs) have shown strong zero-shot potential for marine radar target segmentation using simple text prompts, offering a promising alternative to intensity-based detectors. However, extending frozen VLMs directly to multi-target radar tracking faces three obstacles: category-dominated features cannot separate similar vessels from adjacent clutter, naive coasting creates clutter ghost tracks, and panoramic token merging causes dropouts on small vessels. In this paper, we explore the application of VLMs to marine radar target tracking and propose WeTracker, a zero-shot probabilistic tracking framework operating on frozen VLM weights. From a single forward pass, WeTracker mines interior positives and tight-ring hard negatives to train a lightweight feature adapter online via balanced contrastive learning, widening inter-vessel and target-to-clutter margins. Adapted features drive a radar-calibrated visual-kinematic joint probabilistic data association (JPDA) filter with cumulative track-merit management, suppressing clutter ghosts while maintaining tracks across bridge occlusions. 
Furthermore, when confirmed sub-token targets are missed, local zoom-in VLM re-detection feeds gated candidates back into JPDA, recovering weak small vessels without introducing spurious clutter tracks.
On real Yangtze River radar data, WeTracker outperforms classical radar filters, modern multi-object trackers, and SAM 3 PCS in tracking accuracy, identity preservation, and clutter suppression.
\end{abstract}


% ==============================================================================
% SECTION I: INTRODUCTION
% ==============================================================================
\section{Introduction}
\label{sec:introduction}

Inland Vessel Traffic Service (VTS) radar~\cite{imo_vts,imo_msc192} is a primary all-weather sensor for navigational safety and collision-avoidance supervision in congested waterways. In real-world shore-based marine radar sequences, multi-target tracking must simultaneously maintain continuous, identity-preserving trajectories for navigating vessels spanning a wide range of physical scales alongside stationary navigational buoys. However, radar echoes manifest as colorless, textureless grayscale intensity blobs subject to low-signal-to-noise-ratio (low-SNR) speckle fading, while inland bridge surveillance zones introduce severe high-reflectivity shoreline clutter, bright bridge-induced multipath reflection arcs spanning the main fairway, close-range overtaking merges, and extended bridge occlusions.

Classical radar signal processing pipelines pair two-dimensional (2D) cell-averaging or order-statistic constant false-alarm rate detectors (CA-CFAR~\cite{finn1968cfar}, OS-CFAR~\cite{rohling1983cfar}) with Kalman filtering~\cite{kalman1960} and global nearest neighbor (KF-GNN~\cite{blackman1999,barshalom1995}) or joint probabilistic data association (KF-JPDA~\cite{fortmann1983}). Because intensity-only thresholding cannot distinguish maritime targets from shoreline promontories and bridge piers while point-centroid extraction discards 2D extended-target morphology~\cite{granstrom2017ett}, these pipelines suffer severe false-alarm explosions and frequent identity switches in cluttered inland waterways. Modern visual multi-object trackers (MOT), such as ByteTrack~\cite{zhang2022bytetrack}, OC-SORT~\cite{cao2023ocsort}, and BoT-SORT~\cite{aharon2022botsort}, handle bounding-box motion more effectively. However, they still lose targets when detections drop out during bridge crossings or weak-echo fading. Simply keeping tracks alive with open-loop kinematic prediction quickly produces numerous false-alarm ghost tracks in cluttered environments. Meanwhile, offline-trained video segmentation foundation models (VSFMs), exemplified by Meta Segment Anything Model~3 with Promptable Concept Segmentation (SAM~3 PCS)~\cite{carion2025sam3}, combine promptable segmentation with fixed video memory, but still exhibit whole-track misses on newly entering overtaking vessels, track fragmentation across bridge arcs, and persistent shoreline ghost tracks in radar imagery.

Recently, open vision-language models (VLMs) such as Qwen3-VL~\cite{bai2025qwen3vl} and the unified perception model WeVisOne-VL~\cite{liang2026wevisone} have demonstrated strong zero-shot localization capability: queried with a simple text prompt, a frozen VLM extracts candidate bounding boxes of vessels and buoys directly from raw radar scans while making available shallow dense features from the fifth layer of its Vision Transformer backbone (\texttt{ViT-L5}~\cite{dosovitskiy2021vit}), which preserve the 2D spatial extent of echoes. Yet using frozen VLMs for accurate, low-false-alarm radar tracking under the CLEAR MOT evaluation~\cite{bernardin2008clear} (where all unassociated clutter ghost tracks count as false positives) raises three fundamental challenges:

\begin{figure}[!t]
    \centering
    \subfloat[Raw \texttt{ViT-L5} of VLM (\texttt{T3}: \texttt{Self}=0.71, \texttt{MaxRiv}=0.85, \texttt{Mgn}=$-0.14$)]{%
        \includegraphics[width=\columnwidth]{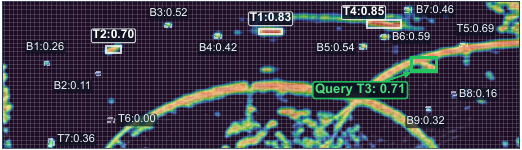}%
        \label{fig:intro_a}%
    }\\[3pt]
    \subfloat[Adapted feature (\texttt{T3}: \texttt{Self}=0.81, \texttt{MaxRiv}=0.68, \texttt{Mgn}=$+0.13$)]{%
        \includegraphics[width=\columnwidth]{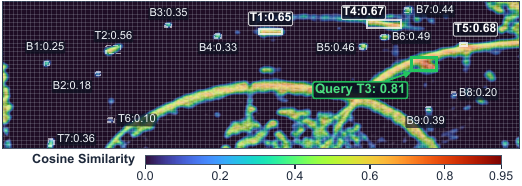}%
        \label{fig:intro_b}%
    }\\[3pt]
    \subfloat[Raw \texttt{ViT-L5} $16{\times}16$]{%
        \includegraphics[width=0.49\columnwidth]{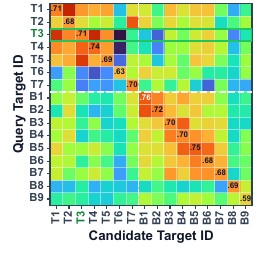}%
        \label{fig:intro_c}%
    }\hfill%
    \subfloat[Adapted feature $16{\times}16$]{%
        \includegraphics[width=0.49\columnwidth]{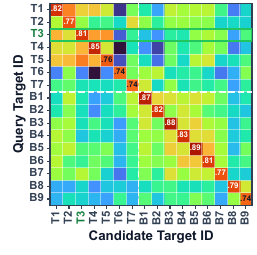}%
        \label{fig:intro_d}%
    }
    \caption{Motivation for online contrastive feature adaptation on real marine radar in the Zhicheng Yangtze River bridge surveillance zone (Frame~57: 7 moving vessels \texttt{T1}--\texttt{T7} and 9 stationary buoys \texttt{B1}--\texttt{B9}; cosine similarity relative to query vessel \texttt{T3}; green box marks query \texttt{T3} and semi-transparent white boxes mark rival vessels and buoys). (a)~Spatial similarity map of raw frozen \texttt{ViT-L5}: pretrained VLM features emphasize coarse foreground semantics over instance uniqueness, so query \texttt{T3} scores only $0.71$ and is surpassed by rival vessels \texttt{T4} ($0.85$) and \texttt{T1} ($0.83$). (b)~Spatial similarity map after online contrastive adaptation: \texttt{T3} self-similarity rises to $0.81$ while rival vessels and bridge/shoreline clutter are suppressed, flipping the margin to $+0.13$. (c)~Pairwise $16\times 16$ inter-target similarity matrix of raw frozen \texttt{ViT-L5}, exhibiting dense off-diagonal confusion across vessel and buoy blocks. (d)~Pairwise $16\times 16$ similarity matrix of the online adapted feature, sharpening into a clean diagonal ridge.}
    \label{fig:intro_contrastive}
\end{figure}

\begin{enumerate}
    \item \textbf{Category-level similarity vs.\ instance-level separability}: As illustrated on real Zhicheng VTS radar in Fig.~\ref{fig:intro_contrastive}, frozen \texttt{ViT-L5} features map visually similar vessel echoes and bright bridge and shoreline clutter into a crowded region of the feature space: querying vessel \texttt{T3} yields stronger spatial responses on rival vessels than on itself (margin $-0.14$, Fig.~\ref{fig:intro_a}).
    \item \textbf{Suppressing clutter ghosts while preserving occlusion continuity}: Detection-only tracking breaks trajectories whenever vessels fade beneath bridge arcs, whereas naive open-loop kinematic coasting produces many clutter ghost tracks along shorelines and multipath echoes.
    \item \textbf{Dropouts of weak, small vessels caused by the panoramic token stride}: In panoramic VLM encoders, spatial patch merging groups adjacent vision tokens into coarse spatial cells ($32\times 32\text{ px}$ per merged token in WeVisOne-VL~\cite{liang2026wevisone}). Weak small vessels occupying less than a single merged token (e.g., \texttt{T6}, $11.0\times 7.6\text{ px}$) suffer consecutive missed detections despite visible raw radar echoes.
\end{enumerate}

To solve these challenges, we propose WeTracker, a zero-shot probabilistic multi-target marine radar tracking framework that operates on frozen pretrained VLM weights without task-specific offline training. Our main contributions are summarized as follows:
\begin{enumerate}
    \item \textbf{Online contrastive feature adaptation on frozen VLM maps}: We attach a lightweight feature adapter to frozen shallow \texttt{ViT-L5} features, trained online from interior target positives and tight-ring local hard negatives with regularized contrastive loss, which widens instance-level angular margins among visually similar vessels and suppresses adjacent shoreline and bridge clutter.
    \item \textbf{Calibrated visual-kinematic JPDA with cumulative track-merit management}: We incorporate adapted box appearance similarity directly into the joint association weight of a radar-calibrated constant-velocity Kalman filter with exact cluster JPDA, paired with a cumulative track-merit management scheme and predicted-box visual verification that jointly suppress clutter ghosts and enable reliable visual-gated coasting.
    \item \textbf{Unified local zoom-in re-detection for missed small targets}: To overcome detection dropouts of small vessels caused by panoramic VLM token merging, we trigger prediction-guided local zoom-in re-detection for confirmed sub-token tracks and fuse gated candidates directly into JPDA, recovering weak small vessels and preserving track continuity without introducing spurious clutter tracks.
\end{enumerate}

% ==============================================================================
% SECTION II: RELATED WORK
% ==============================================================================
\section{Related Work}
\label{sec:related_work}

Our work builds upon four closely related areas: maritime radar multi-target tracking, visual multi-object tracking (MOT), vision-language and segmentation foundation models, and parameter-efficient feature adaptation.

% ------------------------------------------------------------------------------
\subsection{Maritime Radar Multi-Target Tracking}
\label{sec:rw_radar}

Shore-based VTS radar systems~\cite{imo_vts,imo_msc192} traditionally follow a sequential pipeline of adaptive intensity detection, plot centroid extraction, and recursive Bayesian filtering. On the detection side, 2D CA-CFAR~\cite{finn1968cfar} and OS-CFAR~\cite{rohling1983cfar} remain standard baselines, alongside image-domain clutter suppression via fast level sets~\cite{szpak2011} and shallow neural networks~\cite{vicen2009}. On the tracking side, linear Kalman filtering~\cite{kalman1960} combined with global nearest neighbor (GNN) optimal assignment~\cite{blackman1999,barshalom1995,kuhn1955} handles sparse traffic well, while joint probabilistic data association (JPDA)~\cite{barshalom1995,fortmann1983} computes exact marginal association probabilities across competing targets within overlapping validation gates to prevent brittle hard-assignment switches during close encounters.

Classical JPDA assumes a known number of active targets and relies on ad-hoc $M/N$ initiation and deletion rules. To unify data association with probabilistic track management in clutter, Mu\v{s}icki and Evans introduced Joint Integrated Probabilistic Data Association (JIPDA)~\cite{musicki2004jipda}, jointly propagating posterior track existence probabilities across scans. Closely related, sequential track confirmation and termination are classically formalized through Wald's Sequential Probability Ratio Test (SPRT)~\cite{blackman1999,wald1945sprt}, accumulating log-likelihood ratios until confirmation or deletion boundaries are crossed. Extended target tracking (ETT)~\cite{granstrom2017ett} and multiple kernelized correlation filters (MKCF)~\cite{zhou2019mkcf} further exploit 2D target extent and echo intensity profiles beyond point centroids. Nevertheless, conventional intensity-based detectors flood inland riverbanks and bridge arcs with dense clutter plots, and kinematic association alone cannot confirm whether an unmatched predicted location still holds a genuine vessel echo. WeTracker retains exact cluster JPDA~\cite{fortmann1983} modulated by an adapted visual affinity factor and pairs it with a cumulative track-merit management scheme guided by predicted-box visual verification.

% ------------------------------------------------------------------------------
\subsection{Visual MOT and Online Discriminative Representation}
\label{sec:rw_mot}

Mainstream visual MOT pipelines follow the tracking-by-detection paradigm. SORT~\cite{bewley2016} couples bounding-box Kalman filtering with intersection-over-union (IoU) Hungarian matching; ByteTrack~\cite{zhang2022bytetrack} recovers occluded objects via two-stage association of low-confidence boxes; and OC-SORT~\cite{cao2023ocsort} mitigates nonlinear velocity drift during occlusions through observation-centric re-updates. Appearance-aware trackers such as DeepSORT~\cite{wojke2017}, JDE~\cite{wang2020jde}, FairMOT~\cite{zhang2021fairmot}, and BoT-SORT~\cite{aharon2022botsort} augment motion costs with offline-trained re-identification (Re-ID) embeddings. In grayscale marine radar imagery, however, natural-image Re-ID models suffer severe domain shift, large-scale annotated radar identity datasets are unavailable, and directly injecting frozen VLM features fails to separate visually similar hulls. Moreover, matched-output MOT trackers lose recall whenever the detector drops a vessel under bridge arcs, whereas blind open-loop box coasting severely inflates false alarms on exiting targets and shoreline clutter.

Online discriminative tracking, pioneered in single-object visual trackers such as MDNet~\cite{nam2016mdnet}, ATOM~\cite{danelljan2019atom}, and DiMP~\cite{bhat2019dimp}, adapts a lightweight classifier or discriminative filter at test time to separate the target from hard local background clutter. Extending online discriminative learning to multi-target radar scenes requires dynamic track birth/death symmetry, balanced gradients so cached background negatives do not overwhelm inter-vessel separation, and continual template synchronization as online weights evolve. WeTracker resolves these issues through one-to-one tight-ring hard-negative mining, class-balanced online mini-batches, and synchronized weighted-mean prototypes, integrating the adapted features seamlessly into calibrated visual-kinematic JPDA.

% ------------------------------------------------------------------------------
\subsection{Vision-Language and Segmentation Foundation Models}
\label{sec:rw_vlm_sam}

Advances in Vision Transformers (ViT)~\cite{dosovitskiy2021vit}, Feature Pyramid Networks (FPN)~\cite{lin2017fpn}, and query-based detection decoders (DETR~\cite{carion2020detr}, DINO~\cite{zhang2023dino}) have enabled open-vocabulary perception across vision-language and segmentation foundation models. LISA~\cite{lai2024lisa} coupled large language models with mask decoders; Qwen2.5-VL~\cite{bai2025qwen25vl} and Qwen3-VL~\cite{bai2025qwen3vl} strengthened spatial grounding via dynamic resolution and multi-level DeepStack feature fusion; and WeVisOne-VL~\cite{liang2026wevisone} integrated a cross-scale DINO pixel decoder onto Qwen3-VL to jointly output grounded candidate boxes and dense visual feature maps from natural-language prompts. Concurrently, SAM~\cite{kirillov2023sam}, SAM~2~\cite{ravi2025sam2}, and SAM~3~\cite{carion2025sam3} established promptable image and video segmentation, with SAM 3 PCS providing an offline-trained VSFM tracker pairing open-vocabulary concept detection with streaming video memory.

In inland VTS radar imagery, however, generic zero-shot frontends face two persistent failure modes: SAM 3 PCS's elevated new-track initiation threshold misses newly entering overtaking vessels and breaks tracks across bridge arcs, while panoramic VLM token merging induces multi-frame detection dropouts on weak small targets. Rather than relying on heavyweight offline video memory or domain retraining, WeTracker pairs zero-shot WeVisOne-VL with online contrastive feature adaptation for multi-target radar tracking.

% ------------------------------------------------------------------------------
\subsection{Parameter-Efficient Feature Adaptation}
\label{sec:rw_adapter_metric}

Parameter-efficient feature adapters such as CLIP-Adapter~\cite{gao2024clipadapter} preserve pretrained semantic stability while injecting task-specific discriminability through a compact bottleneck branch atop a frozen encoder. We extend this principle to dense spatial radar feature maps via unit-sphere concatenated normalization, yielding an exact convex similarity decomposition between the frozen geometric base and the online-adapted discriminative branch. To widen angular margins among homogeneous radar echoes without the numerical sensitivity of inverse-cosine updates in ArcFace~\cite{deng2019arcface} under small online batches, we combine additive-margin cosine classification (CosFace~\cite{wang2018cosface}, AM-Softmax~\cite{wang2018amsoftmax}) with self-supervised variance-covariance regularization (VICReg~\cite{bardes2022vicreg}) over unlabeled scene cells to prevent dimensional collapse. Small-capacity frozen-feature replay buffers~\cite{chaudhry2019replay} optimized with AdamW~\cite{loshchilov2019adamw} support stable frame-by-frame adaptation without catastrophic forgetting.

\begin{figure*}[!t]
    \centering
    \includegraphics[width=\textwidth]{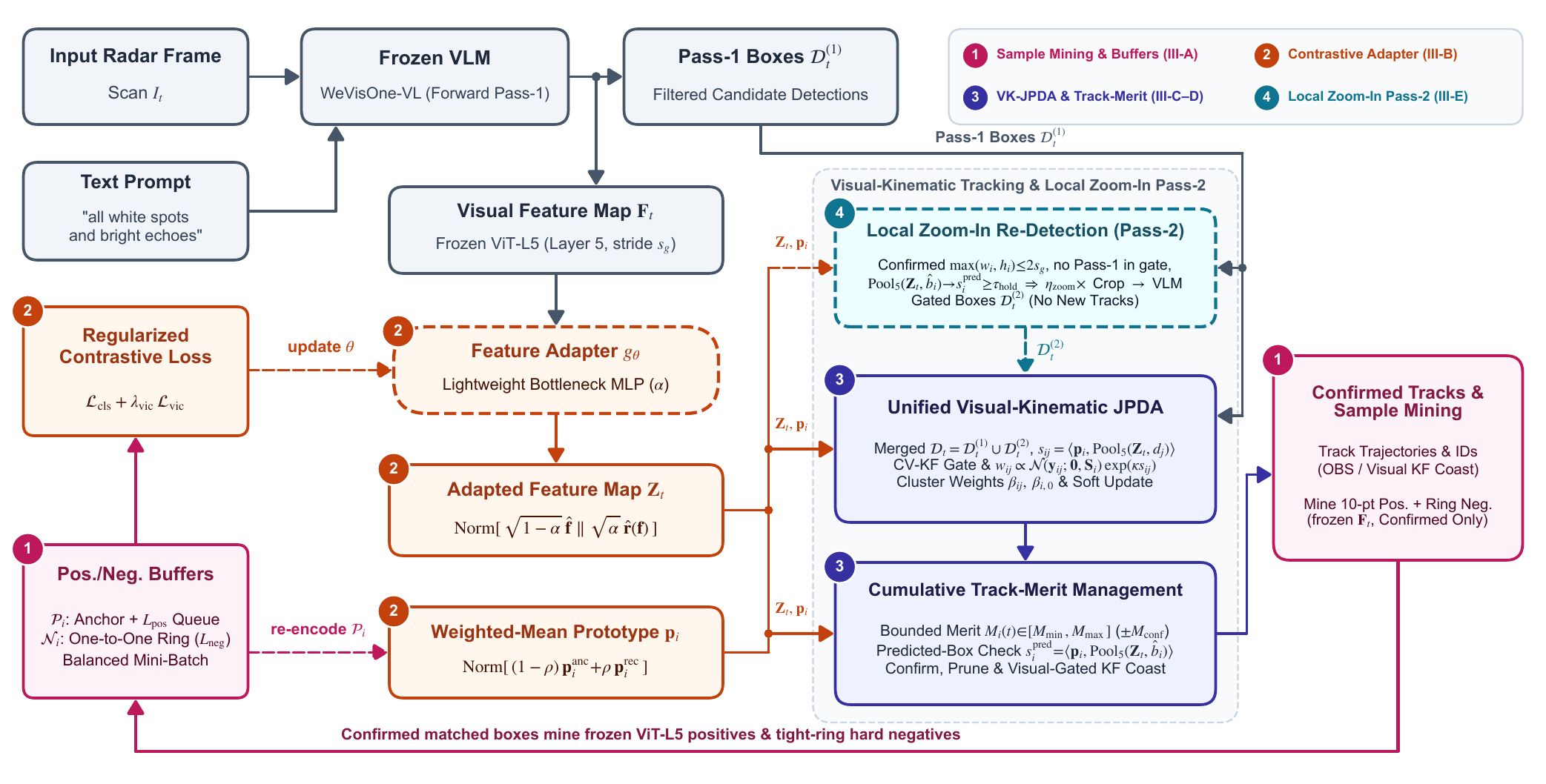}
    \caption{Overall architecture of WeTracker, color- and number-coded to match the four components in Section~\ref{sec:methodology} (light-gray: frozen VLM Pass-1 frontend; (1)~rose: sample mining and asymmetric buffers; (2)~orange: feature adapter and online contrastive learning; (3)~indigo: visual-kinematic JPDA and cumulative track-merit management; (4)~cyan: local zoom-in re-detection Pass-2). A single forward inference (Pass-1) of the frozen VLM (WeVisOne-VL) yields Pass-1 candidate boxes $\mathcal{D}_t^{(1)}$ and the frozen shallow \texttt{ViT-L5} feature map $\mathbf{F}_t$ (Layer~5, stride $s_g$). Module~(2) maps $\mathbf{F}_t$ via the online feature adapter $g_\theta$ to adapted features $\mathbf{Z}_t$, refreshes weighted-mean prototypes $\mathbf{p}_i$, and forwards $(\mathbf{Z}_t, \mathbf{p}_i)$ to Modules~(3) and~(4), where box similarities $s_{ij}$ and predicted-box verification scores $s_i^{\text{pred}}$ are computed by pooling $\mathbf{Z}_t$ over candidate boxes $d_j$ and predicted boxes $\hat{b}_i$, respectively. For confirmed small targets ($\max(w_i,h_i) \le 2s_g$) lacking Pass-1 detections inside their validation gate while satisfying $s_i^{\text{pred}} \ge \tau_{\text{hold}}$, Module~(4) queries the frozen VLM on an $\eta_{\text{zoom}}\times$ zoomed-in local crop around $(\hat{x}_i, \hat{y}_i)$ and merges gated boxes $\mathcal{D}_t^{(2)}$ (restricted to updating existing tracks, with no new tracks initiated) directly into $\mathcal{D}_t = \mathcal{D}_t^{(1)} \cup \mathcal{D}_t^{(2)}$. Module~(3) jointly resolves multi-target association, confirmation, pruning, and visual-gated coasting, while Module~(1) mines confirmed interior positives and tight-ring hard negatives from frozen $\mathbf{F}_t$ back into $\mathcal{P}_i$ and $\mathcal{N}_i$ every scan.}
    \label{fig:wetracker_arch}
\end{figure*}

% ==============================================================================
% SECTION III: METHODOLOGY
% ==============================================================================
\section{Methodology}
\label{sec:methodology}

Given a marine radar scan sequence $\{I_t\}_{t=0}^{T-1}$ and a completely frozen VLM frontend $\mathcal{V}$ (zero-shot WeVisOne-VL~\cite{liang2026wevisone}, prompted with \texttt{"all white spots and bright echoes"}), a single forward inference (Pass-1) on frame $I_t$ produces both candidate bounding boxes and a dense shallow visual feature map:
\begin{equation}
    \mathcal{V}(I_t) \;\longrightarrow\; \Big(\mathcal{D}_t^{(1)} = \{d_{t,j}\}_{j=1}^{M_t},\;\; \mathbf{F}_t \in \mathbb{R}^{C \times H_g \times W_g}\Big),
    \label{eq:vlm_forward}
\end{equation}
where $\mathcal{D}_t^{(1)}$ denotes geometry-filtered candidate boxes inside the water region of interest (ROI), and $\mathbf{F}_t$ is the shallow visual feature map extracted from the fifth Transformer block of WeVisOne-VL's frozen ViT visual backbone (\texttt{ViT-L5}~\cite{dosovitskiy2021vit}), with $C$ channels, grid size $H_g \times W_g$, and spatial stride $s_g$.

Fig.~\ref{fig:wetracker_arch} and Algorithm~\ref{alg:wetracker} summarize the unified architecture and per-frame execution of WeTracker. Built atop the frozen VLM Pass-1 frontend (light-gray blocks in Fig.~\ref{fig:wetracker_arch}), WeTracker comprises four color-coded, tightly coupled modules (all numerical hyperparameter values are listed in Table~\ref{tab:wetracker_hparams}):
\begin{enumerate}
    \item \textbf{Positive/Negative Sample Mining and Asymmetric Buffers} (Section~\ref{sec:sample_mining}, rose blocks/\allowbreak arrows in Fig.~\ref{fig:wetracker_arch}): mines interior target positives and one-to-one tight-ring local hard negatives exclusively from confirmed matched detections into frozen-feature queues $\mathcal{P}_i$ and $\mathcal{N}_i$;
    \item \textbf{Feature Adapter and Online Contrastive Learning} (Section~\ref{sec:online_adapter}, orange blocks/arrows in Fig.~\ref{fig:wetracker_arch}): updates a lightweight bottleneck feature adapter $g_\theta$ via class-balanced CosFace and VICReg losses, refreshing each confirmed target's weighted-mean prototype $\mathbf{p}_i$ every frame and passing $(\mathbf{Z}_t, \mathbf{p}_i)$ to Modules~(3) and~(4) for box-conditioned computation of $s_{ij}$ and $s_i^{\text{pred}}$;
    \item \textbf{Visual-Kinematic JPDA and Cumulative Track-Merit Management} (Sections~\ref{sec:vk_jpda}--\ref{sec:sprt_jipda}, indigo blocks/arrows in Fig.~\ref{fig:wetracker_arch}): fuses adapted box similarities $s_{ij}$ via an exponential affinity factor into a radar-calibrated constant-velocity Kalman filter with exact cluster JPDA, and accumulates a bounded cumulative track-merit score $M_i(t)$ with predicted-box visual verification $s_i^{\text{pred}}$ for track confirmation, deletion, and visual-gated coasting;
    \item \textbf{Local Zoom-In Re-Detection for Missed Small Targets (Pass-2)} (Section~\ref{sec:point_pass2}, cyan block/arrow in Fig.~\ref{fig:wetracker_arch}): when a confirmed small target (smaller than one merged VLM visual token) misses full-frame detection despite persistent predicted-box visual similarity, crops a local patch around its Kalman-predicted position, upsamples it by factor $\eta_{\text{zoom}}$, and feeds gated VLM re-detections $\mathcal{D}_t^{(2)}$ directly into the same unified JPDA step.
\end{enumerate}

% ------------------------------------------------------------------------------
\subsection{Positive/Negative Sample Mining and Asymmetric Buffers}
\label{sec:sample_mining}

\begin{figure*}[!t]
    \centering
    \subfloat[10-point interior positive sampling]{\includegraphics[height=4.95cm]{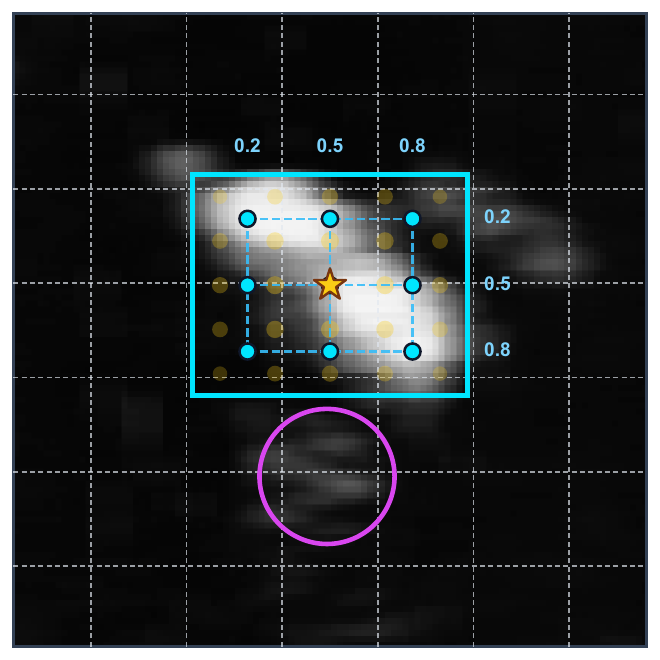}\label{fig:sampling_a}}\hfill
    \subfloat[1--3 cell tight-ring negative mining]{\includegraphics[height=4.95cm]{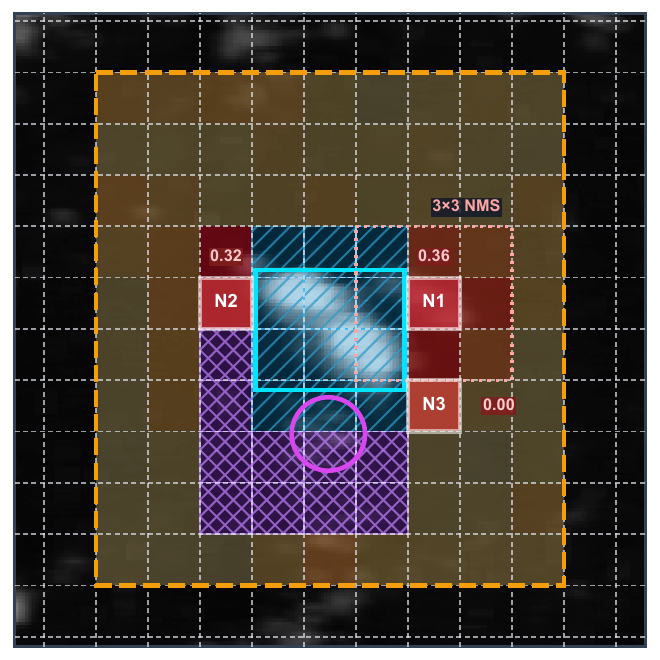}\label{fig:sampling_b}}\hfill
    \subfloat[Asymmetric queues \& balanced batch sampling]{\includegraphics[height=4.95cm]{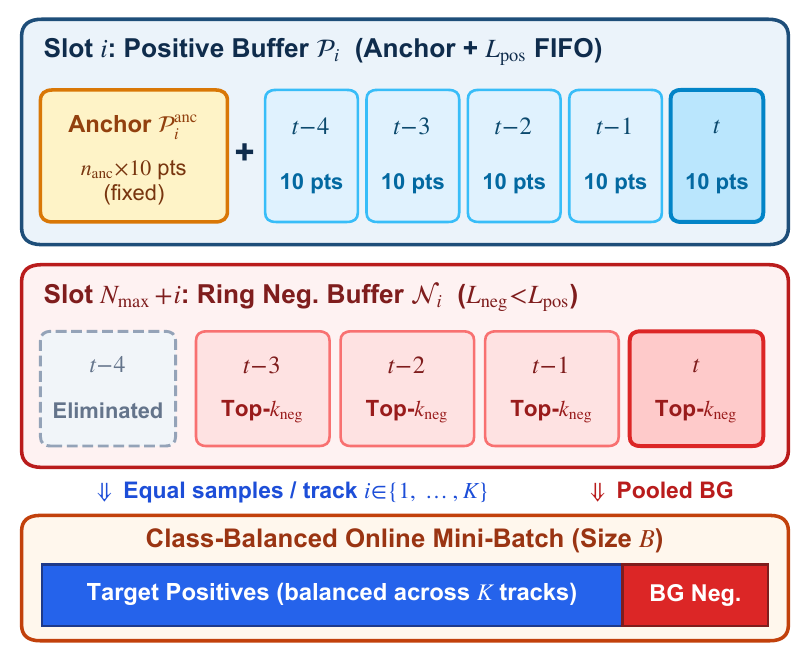}\label{fig:sampling_c}}
    \caption{Online positive/negative sample mining and asymmetric buffer sampling on real Zhicheng VTS radar (Frame~80, frozen \texttt{ViT-L5} feature grid, cyan box: confirmed vessel, purple circle: adjacent buoy). (a)~10-point interior positive sampling combining one center $5\times 5$ Gaussian-pooled core ($\star$) and nine independent interior bilinear points ($\bullet$). (b)~One-to-one tight-ring hard negative mining within $r_{\text{ring}}$ feature cells (dashed amber), masking out both self cells (blue hatch) and neighboring detections with a $\pm 1$-cell safety margin (purple hatch) before greedily selecting the top-$k_{\text{neg}}$ highest-response cells (\texttt{N1}--\texttt{N3}) via $3\times 3$ non-maximum suppression (NMS). (c)~Asymmetric first-in, first-out (FIFO) queues ($L_{\text{pos}}$ vs.\ $L_{\text{neg}}$) and class-balanced online mini-batch sampling.}
    \label{fig:pos_neg_sampling}
\end{figure*}

Whenever a confirmed track $i$ receives a matched observation box $b_i = [x_1, y_1, x_2, y_2]$ (in normalized image coordinates), WeTracker mines positive and local hard-negative samples directly from the frozen backbone map $\mathbf{F}_t$. Caching raw frozen feature vectors guarantees that historical samples can be re-encoded through the latest feature adapter after every online update. Fig.~\ref{fig:pos_neg_sampling} illustrates the three mining and buffering mechanisms on real Zhicheng VTS radar.

\subsubsection{10-Point Interior Positive Sampling}
As shown in Fig.~\ref{fig:sampling_a}, each confirmed match extracts ten unit positive vectors from $\mathbf{F}_t$, comprising nine independent interior bilinear points and one center Gaussian-pooled descriptor:
\begin{itemize}
    \item \textbf{Nine interior bilinear points}: Placed on a $3\times 3$ interior grid at relative coordinates $(r_x, r_y) \in \{0.2, 0.5, 0.8\}^2$ to avoid box-border background leakage. Mapping $(r_x, r_y)$ to continuous feature coordinates $u = (x_1 + r_x(x_2 - x_1))W_g - 0.5$ and $v = (y_1 + r_y(y_2 - y_1))H_g - 0.5$, with $(u_0, v_0) = (\lfloor u \rfloor, \lfloor v \rfloor)$ and $(\Delta u, \Delta v) = (u - u_0, v - v_0)$, 2D bilinear interpolation and $L_2$ normalization yield
    \begin{equation}
    \begin{aligned}
        \tilde{\mathbf{f}}(r_x, r_y) &= \sum_{p,q \in \{0,1\}} \big(1\!-\!p\!+\!(2p\!-\!1)\Delta u\big) \\
        &\;\times \big(1\!-\!q\!+\!(2q\!-\!1)\Delta v\big)\,\mathbf{F}_t(:, v_0\!+\!q, u_0\!+\!p), \\
        \mathbf{f}(r_x, r_y) &= \frac{\tilde{\mathbf{f}}(r_x, r_y)}{\|\tilde{\mathbf{f}}(r_x, r_y)\|_2 + \varepsilon},
    \end{aligned}
    \label{eq:bilinear_norm}
    \end{equation}
    where $\tilde{\mathbf{f}}(r_x, r_y), \mathbf{f}(r_x, r_y) \in \mathbb{R}^C$ share the $C$-dimensional channel space of $\mathbf{F}_t$, and $\varepsilon > 0$ is a small numerical stability constant preventing division by zero (Table~\ref{tab:wetracker_hparams}). Retaining the nine vectors separately preserves spatial echo structure across the bow, midship, and stern.
    \item \textbf{One center $5\times 5$ Gaussian-pooled descriptor}: Over subgrid $(g_a, g_b) \in \{0.1,\allowbreak 0.3,\allowbreak 0.5,\allowbreak 0.7,\allowbreak 0.9\}^2$ with Gaussian width $\sigma$, the $5\times 5$ Gaussian-pooled core positive $\mathbf{f}_{\text{gauss}} \in \mathbb{R}^C$ extracted from $\mathbf{F}_t$ inside box $b_i$ is defined as
    \begin{equation}
    \begin{aligned}
        \tilde{w}_{a,b} &= \exp\!\left(-\frac{(g_a - 0.5)^2 + (g_b - 0.5)^2}{2\sigma^2}\right), \\
        w_{a,b} &= \frac{\tilde{w}_{a,b}}{\sum_{a'=1}^{5}\sum_{b'=1}^{5}\tilde{w}_{a',b'}}, \\
        \mathbf{f}_{\text{gauss}} &= \operatorname{Pool}_5(\mathbf{F}_t, b_i) \\
        &= \operatorname{Norm}\!\left(\sum_{a=1}^{5}\sum_{b=1}^{5} w_{a,b}\,\tilde{\mathbf{f}}(g_a, g_b)\right),
    \end{aligned}
    \label{eq:gaussian_pool}
    \end{equation}
    where $\tilde{\mathbf{f}}(g_a, g_b) \in \mathbb{R}^C$ denotes bilinear sampling of $\mathbf{F}_t$ inside box $b_i$ via Eq.~\eqref{eq:bilinear_norm} and $\operatorname{Norm}(\cdot)$ applies $L_2$ normalization with stability constant $\varepsilon$ as in Eq.~\eqref{eq:bilinear_norm}. This provides a speckle-resistant core positive; the identical $5\times 5$ Gaussian pooling operator $\operatorname{Pool}_5(\cdot, \cdot)$ is likewise applied to the adapted feature map $\mathbf{Z}_t \in \mathbb{R}^{(C+D_r)\times H_g \times W_g}$ (yielding $(C+D_r)$-dimensional unit vectors) for box-level association and predicted-box visual verification in Sections~\ref{sec:vk_jpda}--\ref{sec:sprt_jipda}.
\end{itemize}

\subsubsection{One-to-One Tight-Ring Hard Negative Mining}
Following local hard-background mining~\cite{nam2016mdnet,bhat2019dimp} (Fig.~\ref{fig:sampling_b}), each active confirmed track slot $i \in \{1, \dots, N_{\max}\}$ is paired one-to-one with a dedicated background slot $N_{\max} + i$ (both released upon track deletion). Expanding track $i$'s self-cell footprint $\Omega_i^{\text{self}}$ outward by $r_{\text{ring}}$ feature cells forms the local ring $\Omega_i^{\text{ring}}$, from which self cells and a $\pm 1$-cell safety margin $\Omega_j^{\pm 1}$ around every other detection $b_j$ ($j \neq i$) are excluded:
\begin{equation}
    \Omega_i^{\text{valid}} = \Omega_i^{\text{ring}} \setminus \left(\Omega_i^{\text{self}} \cup \bigcup_{j \neq i} \Omega_j^{\pm 1}\right).
    \label{eq:ring_valid}
\end{equation}
We evaluate track $i$'s dense cosine similarity map $\mathcal{S}_i(u,v) = \langle \mathbf{p}_i, \mathbf{Z}_t(:, v, u)\rangle$, where $\mathbf{Z}_t = g_\theta(\mathbf{F}_t) \in \mathbb{R}^{(C+D_r)\times H_g \times W_g}$ denotes the adapted feature map transformed pointwise from $\mathbf{F}_t$ by the online feature adapter $g_\theta$ (defined in Section~\ref{sec:online_adapter}, Eqs.~\eqref{eq:residual_branch}--\eqref{eq:concat_adapter}; defaulting to $\mathbf{F}_t$ prior to initial adapter training), and $\mathbf{p}_i$ is track $i$'s weighted-mean prototype (Eq.~\eqref{eq:proto_refresh}). Over $\mathcal{S}_i$, $k_{\text{neg}}$ hard-negative cells are chosen greedily with $3\times 3$ non-maximum suppression (NMS):
\begin{equation}
\begin{aligned}
    (u_{\ell}^*, v_{\ell}^*) &= \argmax_{(u,v) \in \Omega_i^{(\ell)}} \mathcal{S}_i(u, v), \\
    \Omega_i^{(\ell+1)} &= \Omega_i^{(\ell)} \setminus \mathcal{N}_{3\times 3}(u_{\ell}^*, v_{\ell}^*), \qquad \ell = 1, \dots, k_{\text{neg}},
\end{aligned}
\label{eq:ring_nms}
\end{equation}
starting from $\Omega_i^{(1)} = \Omega_i^{\text{valid}}$, and storing the frozen vectors $\mathbf{F}_t(:, v_{\ell}^*, u_{\ell}^*)$ in $\mathcal{N}_i$.

\subsubsection{Asymmetric Sliding Queues}
Inspired by tiny episodic replay~\cite{chaudhry2019replay} (Fig.~\ref{fig:sampling_c}), positive and negative queues adopt asymmetric temporal windows: $\mathcal{P}_i$ combines a permanent anchor set $\mathcal{P}_i^{\text{anc}}$ ($n_{\text{anc}}$ repeats of the confirmation-frame positive samples, never eliminated) with a recent first-in, first-out (FIFO) queue $\mathcal{P}_i^{\text{rec}}$ spanning $L_{\text{pos}}$ scans, whereas $\mathcal{N}_i$ keeps only the latest $L_{\text{neg}}$ scans so optimization adapts swiftly to shifting shoreline piers and clutter. Tentative tracks never write into $\mathcal{P}_i$ or $\mathcal{N}_i$, protecting the contrastive embedding space from transient clutter contamination.

% ------------------------------------------------------------------------------
\subsection{Feature Adapter and Online Contrastive Learning}
\label{sec:online_adapter}

\subsubsection{Feature Adapter Network}
Keeping all VLM backbone weights frozen, given any frozen backbone feature vector $\mathbf{f} \in \mathbb{R}^C$, whether an already unit-norm positive sample from Eqs.~\eqref{eq:bilinear_norm}--\eqref{eq:gaussian_pool} or an unnormalized backbone cell $\mathbf{F}_t(:, v, u)$ such as a ring hard negative or dense scene cell, we first apply $\hat{\mathbf{f}} = \operatorname{Norm}(\mathbf{f}) \in \mathbb{R}^C$. A lightweight two-layer bottleneck feature adapter~\cite{gao2024clipadapter} with projection weights $\mathbf{W}_1 \in \mathbb{R}^{D_h \times C}$, $\mathbf{W}_2 \in \mathbb{R}^{D_r \times D_h}$, and dropout probability $p_{\text{drop}}$ then maps $\hat{\mathbf{f}}$ into a compact discriminative branch $\mathbf{r}(\mathbf{f}) \in \mathbb{R}^{D_r}$:
\begin{equation}
\begin{aligned}
    \mathbf{r}(\mathbf{f}) &= \mathbf{W}_2\,\operatorname{Dropout}\!\Big(\operatorname{GELU}\big(\operatorname{LN}(\mathbf{W}_1 \hat{\mathbf{f}})\big)\Big), \\
    \hat{\mathbf{r}}(\mathbf{f}) &= \operatorname{Norm}\!\big(\mathbf{r}(\mathbf{f})\big),
\end{aligned}
\label{eq:residual_branch}
\end{equation}
where $\operatorname{LN}(\cdot)$ and $\operatorname{GELU}(\cdot)$ denote layer normalization and the Gaussian error linear unit activation, respectively. A mixing weight $\alpha \in (0, 1)$ concatenates the frozen base and adapted branch on the unit sphere to form $\mathbf{z}(\mathbf{f}) = g_\theta(\mathbf{f}) \in \mathbb{R}^{C + D_r}$:
\begin{equation}
    \mathbf{z}(\mathbf{f}) = \operatorname{Norm}\!\Big(\big[\,\sqrt{1 - \alpha}\,\hat{\mathbf{f}} \;\big\|\; \sqrt{\alpha}\,\hat{\mathbf{r}}(\mathbf{f})\,\big]\Big),
    \label{eq:concat_adapter}
\end{equation}
where $\|$ denotes vector concatenation along the channel dimension. The inner product of two adapted vectors $\mathbf{z}_a, \mathbf{z}_b$ satisfies an exact convex similarity decomposition:
\begin{equation}
    \langle \mathbf{z}_a, \mathbf{z}_b \rangle = (1 - \alpha)\,\langle \hat{\mathbf{f}}_a, \hat{\mathbf{f}}_b \rangle + \alpha\,\langle \hat{\mathbf{r}}_a, \hat{\mathbf{r}}_b \rangle.
    \label{eq:cosine_decomp}
\end{equation}
Thus $(1-\alpha)$ of the similarity energy remains anchored to the noise-resistant frozen representation while $\alpha$ injects instance-discriminative separation across the dense adapted map $\mathbf{Z}_t = g_\theta(\mathbf{F}_t)$.

\subsubsection{Class-Balanced Contrastive Optimization}
At each gradient step, a target-to-background balanced mini-batch of size $B$ (Fig.~\ref{fig:sampling_c}) draws an equal number of positive samples per track uniformly across all $K$ active confirmed tracks $\mathcal{P}_i$, paired with a fixed proportion of pooled negatives drawn from $\bigcup_{i=1}^K \mathcal{N}_i$ (retaining background slot labels $N_{\max} + i$). Over active slots $\mathcal{A}_t$, we jointly minimize CosFace~\cite{wang2018cosface,wang2018amsoftmax} and VICReg~\cite{bardes2022vicreg} regularization via AdamW~\cite{loshchilov2019adamw} ($T_{\text{init}}$ steps upon first confirmation, then $T_{\text{on}}$ incremental steps per scan):
\begin{equation}
    \mathcal{L}_{\text{cls}} = -\frac{1}{B} \sum_{n=1}^{B} \log \frac{e^{s(\langle \mathbf{z}_n, \hat{\mathbf{w}}_{y_n} \rangle - m)}}{e^{s(\langle \mathbf{z}_n, \hat{\mathbf{w}}_{y_n} \rangle - m)} + \sum_{c \in \mathcal{A}_t \setminus \{y_n\}} e^{s\langle \mathbf{z}_n, \hat{\mathbf{w}}_c \rangle}},
    \label{eq:cosface}
\end{equation}
\begin{equation}
\begin{aligned}
    \mathcal{L}_{\text{vic}}(\mathbf{U}) &= \frac{1}{D_r} \sum_{j=1}^{D_r} \max\!\Big(0,\; 1 - \sqrt{\operatorname{Var}(\mathbf{U}_{:,j}) + \varepsilon_{\text{vic}}}\Big) \\
    &\quad + \frac{\beta_{\text{cov}}}{D_r} \sum_{j \neq k} \big[\operatorname{Cov}(\mathbf{U})\big]_{j,k}^2,
\end{aligned}
\label{eq:vicreg}
\end{equation}
\begin{equation}
    \mathcal{L} = \mathcal{L}_{\text{cls}} + \lambda_{\text{vic}}\,\mathcal{L}_{\text{vic}},
    \label{eq:total_loss}
\end{equation}
where $B$ denotes the mini-batch size, $\mathbf{z}_n = g_\theta(\mathbf{f}_n)$ is the adapted embedding of the $n$-th sample in the mini-batch, $y_n \in \mathcal{A}_t$ is its ground-truth active slot label ($y_n = i$ for positive samples from $\mathcal{P}_i$ and $y_n = N_{\max} + i$ for ring negatives from $\mathcal{N}_i$), $\hat{\mathbf{w}}_c = \operatorname{Norm}(\mathbf{w}_c) \in \mathbb{R}^{C+D_r}$ is the $L_2$-normalized learnable proxy weight vector of active slot $c \in \mathcal{A}_t \subseteq \{1, \dots, 2N_{\max}\}$ (with $1 \le c \le N_{\max}$ indexing confirmed target slots and $N_{\max} + 1 \le c \le 2N_{\max}$ indexing their paired ring-negative slots) in the online classification head, which interacts with each adapted embedding $\mathbf{z}_n$ through the cosine inner product $\langle \mathbf{z}_n, \hat{\mathbf{w}}_c \rangle$ (acting as a directional class center jointly updated with $g_\theta$ by AdamW to pull $\mathbf{z}_n$ toward its own slot proxy $\hat{\mathbf{w}}_{y_n}$ and repel it from all rival target and ring-negative proxies $\hat{\mathbf{w}}_c$, $c \neq y_n$, without requiring pairwise sample comparisons), $(s, m)$ are CosFace scale and cosine margin, $(\lambda_{\text{vic}}, \beta_{\text{cov}})$ weight variance-covariance regularization, $\varepsilon_{\text{vic}} > 0$ is the variance-floor numerical stability constant (Table~\ref{tab:wetracker_hparams}), and $\mathbf{U} \in \mathbb{R}^{N_u \times D_r}$ stacks the pre-normalized adapted branch outputs $\mathbf{r}(\mathbf{f})$ of $N_u$ unlabeled spatial cells randomly sampled from $\mathbf{F}_t$. Letting $\bar{\mathbf{u}} = \frac{1}{N_u}\sum_{n=1}^{N_u}\mathbf{U}_{n,:}^\top \in \mathbb{R}^{D_r}$ denote the channel mean column vector, $\mathbf{1} \in \mathbb{R}^{N_u}$ the all-ones column vector, and $\tilde{\mathbf{U}} = \mathbf{U} - \mathbf{1}\bar{\mathbf{u}}^\top \in \mathbb{R}^{N_u \times D_r}$ the zero-mean matrix, $\operatorname{Var}(\mathbf{U}_{:,j}) = \frac{1}{N_u}\sum_{n=1}^{N_u}\tilde{U}_{n,j}^2$ is the empirical variance of channel $j$ across the $N_u$ unlabeled cells, and $\operatorname{Cov}(\mathbf{U}) = \frac{1}{N_u - 1}\tilde{\mathbf{U}}^\top\tilde{\mathbf{U}} \in \mathbb{R}^{D_r \times D_r}$ is the $D_r \times D_r$ inter-channel sample covariance matrix, where $[\operatorname{Cov}(\mathbf{U})]_{j,k}$ denotes its $(j, k)$-th off-diagonal scalar entry ($j \neq k$) summed squared to decorrelate distinct feature channels.

Equations~\eqref{eq:cosface} and~\eqref{eq:vicreg} play complementary roles that must act jointly for reliable online adaptation. In Eq.~\eqref{eq:cosface}, because both $\mathbf{z}_n$ and $\hat{\mathbf{w}}_c$ are unit-normalized, each inner product equals the cosine of their angular separation on the hypersphere. Subtracting the positive cosine margin $m$ from the true slot $y_n$ (scaled by $s$) compels the optimizer to enforce $\langle \mathbf{z}_n, \hat{\mathbf{w}}_{y_n} \rangle \ge \langle \mathbf{z}_n, \hat{\mathbf{w}}_c \rangle + m$ against every rival vessel and tight-ring negative slot $c \neq y_n$. Since the frozen base term in Eq.~\eqref{eq:cosine_decomp} is fixed and crowded across similar hulls, gradients concentrate in the adapted branch $\hat{\mathbf{r}}(\mathbf{f})$, compacting intra-target embeddings while pushing rival vessels and adjacent clutter into well-separated angular sectors. However, because only a small number of active tracks are present online, minimizing Eq.~\eqref{eq:cosface} alone can satisfy the margin on cached samples while collapsing $\mathbf{r}(\mathbf{f})$ onto a low-dimensional subspace that overfits current boxes and degrades generalization to unseen clutter or newly entering vessels. Equation~\eqref{eq:vicreg} prevents this dimensional collapse across $N_u$ unlabeled scene cells by forcing each channel variance above unity and penalizing off-diagonal inter-channel covariances, keeping the $D_r$-dimensional adapted subspace full-rank and decorrelated so that CosFace's angular repulsion expands cleanly across the entire radar scene.

\begin{figure*}[!t]
    \centering
    \includegraphics[width=\textwidth]{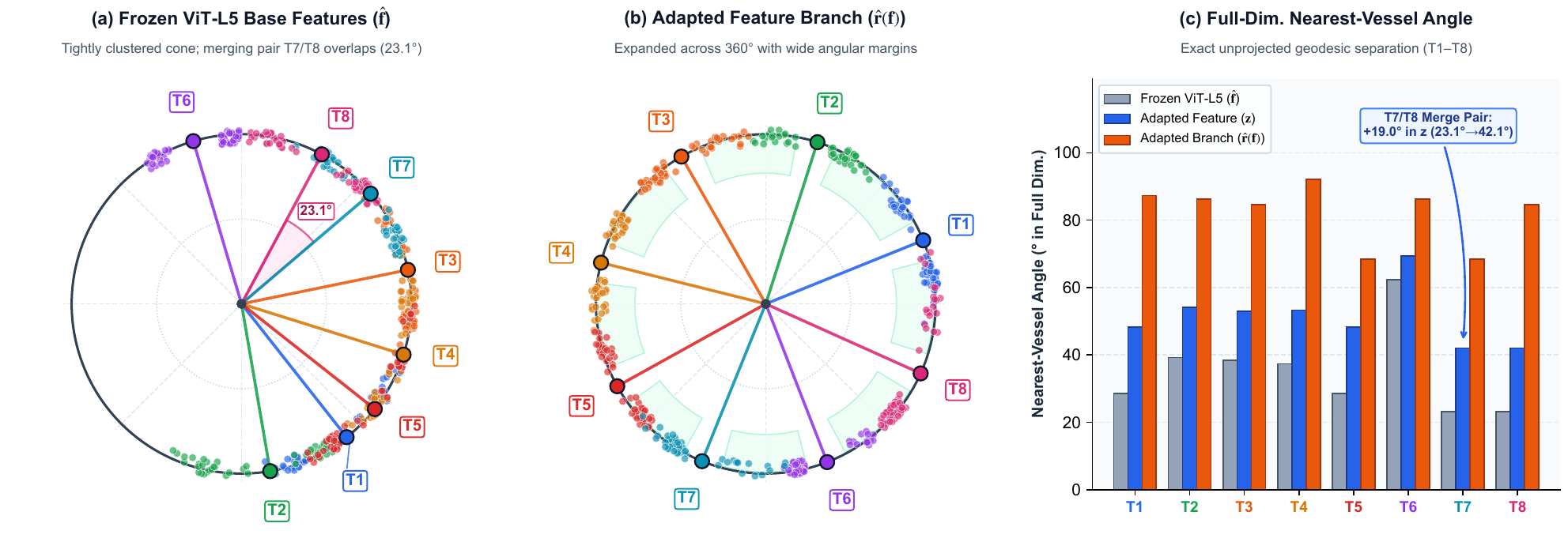}
    \caption{Angular separation of the eight real moving vessels (\texttt{T1}--\texttt{T8}) on Zhicheng VTS radar at Frame~90 (during the close overtaking merge of \texttt{T7} and \texttt{T8}). (a)~Frozen \texttt{ViT-L5} base features $\hat{\mathbf{f}}$ cluster into a narrow cone, separating \texttt{T7}/\texttt{T8} by only $23.1^\circ$ (shaded sector, 2D unit-circle projection preserving the exact $23.1^\circ$ geodesic angle of the closest merging pair). (b)~Online contrastive adaptation spreads all eight vessels uniformly across $360^\circ$ in the adapted feature branch $\hat{\mathbf{r}}(\mathbf{f})$. (c)~Exact full-dimensional nearest-vessel angular margins verify that the adapted feature $\mathbf{z}$ expands average nearest-vessel separation (from $35.1^\circ$ to $51.3^\circ$) and nearly doubles the \texttt{T7}/\texttt{T8} margin from $23.1^\circ$ to $42.1^\circ$ ($+19.0^\circ$).}
    \label{fig:unit_circle}
\end{figure*}

Fig.~\ref{fig:unit_circle} demonstrates this angular separation at Frame~90 during the close overtaking of \texttt{T7} and \texttt{T8}, expanding the full-dimensional nearest-vessel angle from $35.1^\circ$ to $51.3^\circ$ and nearly doubling the critical \texttt{T7}/\texttt{T8} margin ($23.1^\circ \to 42.1^\circ$).

\subsubsection{Weighted-Mean Prototype Update}
After each frame update of the feature adapter parameters to $\theta_t$, each confirmed track's target prototype $\mathbf{p}_i$ is recomputed directly from its cached frozen positive buffers $\mathcal{P}_i^{\text{anc}}$ and $\mathcal{P}_i^{\text{rec}}$ as a weighted mean in the newly updated feature space:
\begin{equation}
\begin{aligned}
    \mathbf{p}_i^{\text{anc}} &= \operatorname{Norm}\!\left(\frac{1}{|\mathcal{P}_i^{\text{anc}}|} \sum_{\mathbf{f} \in \mathcal{P}_i^{\text{anc}}} g_{\theta_t}(\mathbf{f})\right), \\
    \mathbf{p}_i^{\text{rec}} &= \operatorname{Norm}\!\left(\frac{1}{|\mathcal{P}_i^{\text{rec}}|} \sum_{\mathbf{f} \in \mathcal{P}_i^{\text{rec}}} g_{\theta_t}(\mathbf{f})\right), \\
    \mathbf{p}_i &= \operatorname{Norm}\!\big((1-\rho)\,\mathbf{p}_i^{\text{anc}} + \rho\,\mathbf{p}_i^{\text{rec}}\big),
\end{aligned}
\label{eq:proto_refresh}
\end{equation}
where $\rho \in (0, 1)$ balances historical anchor stability against gradual heading and scale adaptation, and re-encoding through $g_{\theta_t}$ ensures $\mathbf{p}_i$ remains strictly aligned with the current feature map $\mathbf{Z}_t$.

% ------------------------------------------------------------------------------
\subsection{Calibrated Visual-Kinematic JPDA Association}
\label{sec:vk_jpda}

Each active track $i$ maintains a 4-state constant-velocity (CV) Kalman filter~\cite{kalman1960}:
\begin{equation}
    \mathbf{x}_i(t) = \big[x_i(t),\; y_i(t),\; v_{x,i}(t),\; v_{y,i}(t)\big]^\top \in \mathbb{R}^4,
    \label{eq:kf_state}
\end{equation}
where $(x_i(t), y_i(t))$ denotes track $i$'s pixel center coordinates on scan $t$ and $(v_{x,i}(t), v_{y,i}(t))$ denotes its corresponding per-scan pixel velocity components ($\text{px/scan}$), with single-scan prediction ($\Delta t = 1$):
\begin{equation}
\begin{aligned}
    \mathbf{x}_i(t\mid t-1) &= \mathbf{F}_{\text{cv}}\,\mathbf{x}_i(t-1\mid t-1), \\
    \mathbf{P}_i(t\mid t-1) &= \mathbf{F}_{\text{cv}}\,\mathbf{P}_i(t-1\mid t-1)\,\mathbf{F}_{\text{cv}}^\top + \mathbf{Q}, \\
    \mathbf{S}_i(t) &= \mathbf{H}\,\mathbf{P}_i(t\mid t-1)\,\mathbf{H}^\top + \mathbf{R},
\end{aligned}
\label{eq:kf_predict}
\end{equation}
where
\begin{equation}
    \mathbf{F}_{\text{cv}} = \begin{bmatrix}\mathbf{I}_2 & \mathbf{I}_2 \\ \mathbf{0}_2 & \mathbf{I}_2\end{bmatrix}, \quad
    \mathbf{H} = \begin{bmatrix}\mathbf{I}_2 & \mathbf{0}_2\end{bmatrix},
\end{equation}
with $\mathbf{I}_2 \in \mathbb{R}^{2\times 2}$ and $\mathbf{0}_2 \in \mathbb{R}^{2\times 2}$ denoting the $2\times 2$ identity and zero matrices (so $\mathbf{F}_{\text{cv}} \in \mathbb{R}^{4\times 4}$ advances position by one scan of velocity and $\mathbf{H} \in \mathbb{R}^{2\times 4}$ extracts the 2D position coordinates), process noise covariance $\mathbf{Q} = \operatorname{diag}(q_p, q_p, q_v, q_v)$ (where $q_p$ is the $x, y$ position process variance in $\text{px}^2$ and $q_v$ is the $v_x, v_y$ velocity process variance in $\text{px}^2/\text{scan}^2$ modeling scan-to-scan maneuver uncertainty), measurement covariance $\mathbf{R} = r_m \mathbf{I}_2$ (position measurement variance $r_m$), and initial covariance $\mathbf{P}_i(0) = \operatorname{diag}(r_m, r_m, p_{0,v}, p_{0,v})$ (initial velocity variance $p_{0,v}$).

\subsubsection{Radar-Calibrated Kinematic Noise}
Unlike agile pedestrians in natural-image MOT, inland vessels exhibit high physical hull inertia (low scan-to-scan acceleration) paired with noticeable bounding-box centroid jitter from VLM segmentation. In our algorithm, this radar calibration is directly embodied in the Kalman noise covariances $(\mathbf{Q}, \mathbf{R}, \mathbf{P}_i(0))$ of Eq.~\eqref{eq:kf_predict}: relative to high-maneuverability visual-MOT defaults, calibrating the filter with low position/velocity process variances $(q_p, q_v)$ and low initial velocity variance $p_{0,v}$ alongside realistic higher measurement variance $r_m$ (Table~\ref{tab:wetracker_hparams}) moderates the Kalman gain $\mathbf{K}_i$ and prevents velocity estimates from overfitting single-frame box jitter, keeping predicted trajectories accurately aligned with actual ship headings across prolonged bridge occlusions (validated in Section~\ref{sec:exp_ablation}).

\subsubsection{Validation Gating and Visual-Kinematic Affinity}
Let $\mathcal{D}_t = \mathcal{D}_t^{(1)} \cup \mathcal{D}_t^{(2)}$ denote the unified set of candidate detection boxes available at scan $t$ (combining Pass-1 boxes and any Pass-2 local zoom-in boxes from Section~\ref{sec:point_pass2}). For candidate box $d_j \in \mathcal{D}_t$ with pixel centroid $\mathbf{c}_j = [c_{x,j}, c_{y,j}]^\top$ and innovation $\mathbf{y}_{ij} = \mathbf{c}_j - \mathbf{H}\mathbf{x}_i(t\mid t-1)$, pair $(i, j)$ passes the validation gate if and only if both Euclidean and squared Mahalanobis distances satisfy
\begin{equation}
\begin{aligned}
    \|\mathbf{y}_{ij}\|_2 &\le \min\!\big(R_{\max},\; R_{\text{euc}} + \delta_R (k_i - 1)\big), \\
    d_{M,ij}^2 &= \mathbf{y}_{ij}^\top \mathbf{S}_i(t)^{-1} \mathbf{y}_{ij} \le \gamma,
\end{aligned}
\label{eq:jpda_gate}
\end{equation}
where $k_i = t - t_i^{\text{last}} \ge 1$ is the number of elapsed radar scans since track $i$'s last matched observation ($k_i = 1$ on consecutive hits, expanding the Euclidean radius by $\delta_R$ per missed scan up to $R_{\max}$), and $\gamma$ is the two-degree-of-freedom chi-squared gate threshold corresponding to gate probability $P_G$.

For every validated pair $(i, j)$, we extract the box-level appearance descriptor of candidate box $d_j$ by applying the $5\times 5$ Gaussian pooling operator $\operatorname{Pool}_5(\mathbf{Z}_t, d_j)$ (Eq.~\eqref{eq:gaussian_pool}) to the adapted feature map $\mathbf{Z}_t$ (or raw $\mathbf{F}_t$ prior to adapter initialization) and compute its cosine similarity to track $i$'s weighted-mean prototype $\mathbf{p}_i$:
\begin{equation}
    s_{ij} = \big\langle \mathbf{p}_i,\; \operatorname{Pool}_5(\mathbf{Z}_t, d_j) \big\rangle.
    \label{eq:box_sim}
\end{equation}
Augmenting Bar-Shalom's classical JPDA measurement-to-clutter likelihood ratio~\cite{barshalom1995,fortmann1983} with an exponential visual similarity factor yields the joint visual-kinematic association weight:
\begin{equation}
    w_{ij} = \frac{P_D\,\mathcal{N}\!\big(\mathbf{y}_{ij};\,\mathbf{0},\,\mathbf{S}_i(t)\big)}{\tilde{\lambda}_c\,P_G}\cdot\exp\!\big(\kappa\,s_{ij}\big),
    \label{eq:vk_weight}
\end{equation}
where $P_D$ is the preset prior target detection probability, $P_G$ is the gate probability (the probability that a true target measurement falls inside the validation gate $d_{M,ij}^2 \le \gamma$), $\tilde{\lambda}_c$ is the effective spatial clutter density, and $\kappa > 0$ controls visual sharpness. Here, $\exp(\kappa s_{ij})$ serves as an exponential appearance affinity factor modulating the kinematic likelihood ratio. When multiple vessels share overlapping kinematic gates, $\exp(\kappa s_{ij})$ strongly boosts the association weight of visually matching detections; when visual similarities are comparable across candidates, association naturally falls back to the Kalman kinematic likelihood.

\begin{figure*}[!t]
    \centering
    \includegraphics[width=0.90\textwidth]{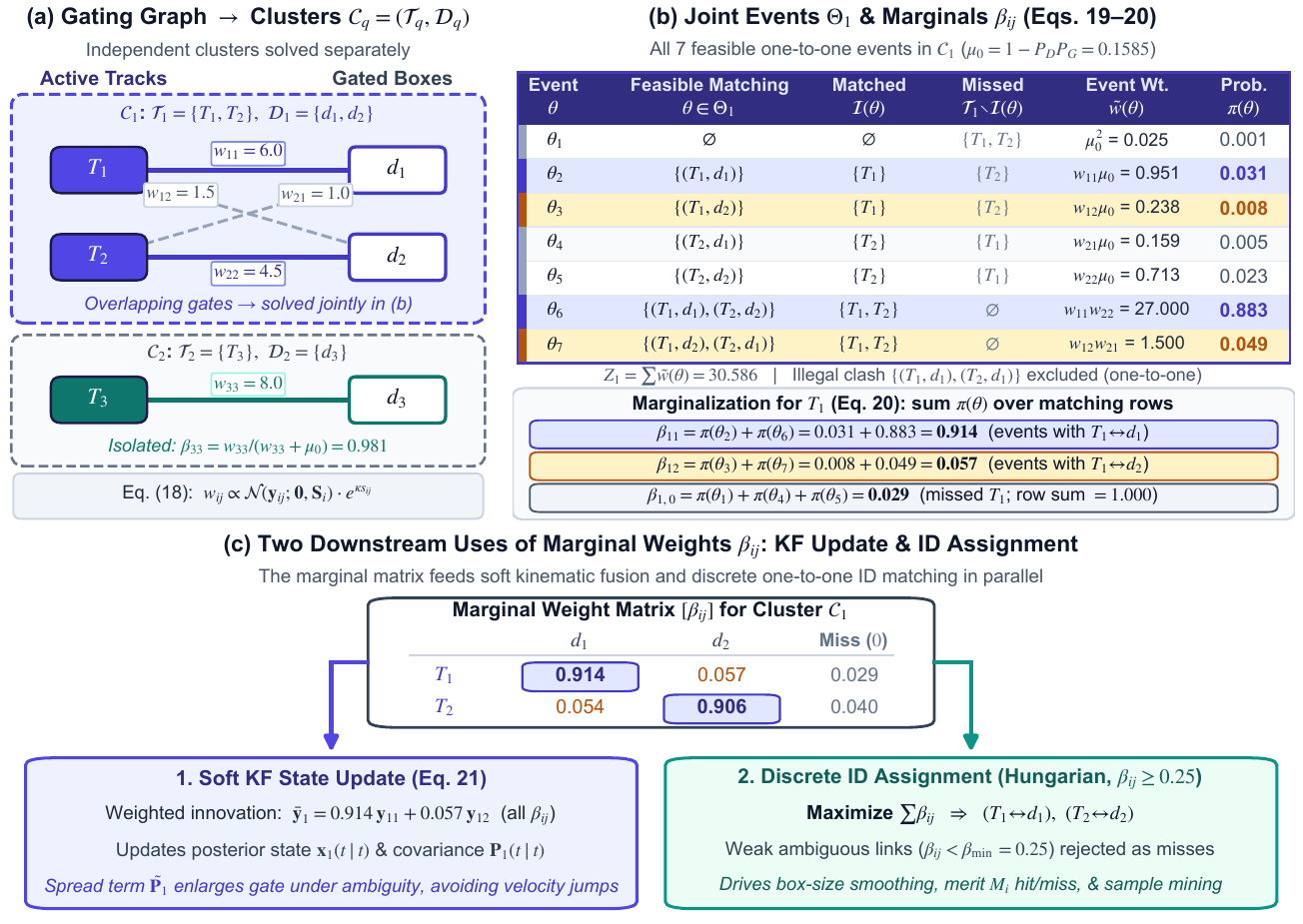}
    \caption{Illustration of exact cluster JPDA marginalization and the two downstream uses of marginal weights $\beta_{ij}$. (a)~Partitioning the bipartite validation graph into independent connected clusters $\mathcal{C}_q = (\mathcal{T}_q, \mathcal{D}_q)$: overlapping tracks $\{T_1, T_2\}$ share $\{d_1, d_2\}$ and are solved jointly in $\mathcal{C}_1$, whereas isolated track $T_3$ forms $\mathcal{C}_2$ with closed-form $\beta_{33} = w_{33}/(w_{33}+\mu_0) = 0.981$ (where $\mu_0 = 1 - P_D P_G$). (b)~Exhaustive enumeration of all seven feasible one-to-one joint events $\theta \in \Theta_1$ in $\mathcal{C}_1$ (distinguishing matched tracks $\mathcal{I}(\theta)$ from missed tracks $\mathcal{T}_1 \setminus \mathcal{I}(\theta)$ and excluding illegal many-to-one clashes), followed by marginal summation (Eq.~\eqref{eq:jpda_marginals}) to compute $\beta_{11}$, $\beta_{12}$, and $\beta_{1,0}$. (c)~The resulting marginal weight matrix $[\beta_{ij}]$ feeds two parallel downstream operations: soft Kalman state/covariance fusion (Eq.~\eqref{eq:jpda_update}) using all $\beta_{ij}$, and thresholded Hungarian matching ($\beta_{ij} \ge \beta_{\min}$) for discrete one-to-one ID assignment.}
    \label{fig:jpda_cluster}
\end{figure*}

\subsubsection{Exact Cluster JPDA Marginalization and Soft Update}
As illustrated in Fig.~\ref{fig:jpda_cluster}, exact JPDA marginalization proceeds in two steps before updating tracks. First, the bipartite validation graph is partitioned into independent connected clusters $\mathcal{C}_q = (\mathcal{T}_q, \mathcal{D}_q)$ (Fig.~\ref{fig:jpda_cluster}(a)), where $\mathcal{T}_q$ is a subset of tracks with overlapping validation gates and $\mathcal{D}_q$ is their shared set of validated detections. Because tracks in distinct clusters share no gated detections, each cluster is solved independently, keeping exact joint event enumeration real-time (e.g., an isolated single-track cluster reduces to two events and a closed-form scalar ratio). Second, within each cluster $\mathcal{C}_q$, let $\Theta_q$ denote the complete set of all feasible one-to-one joint association events $\theta \subseteq \mathcal{T}_q \times \mathcal{D}_q$ in which each track matches at most one detection and each detection is assigned to at most one track (including partial matchings and the all-miss event $\theta = \emptyset$). For any event $\theta \in \Theta_q$, let $\mathcal{I}(\theta) = \{i \in \mathcal{T}_q : \exists j \in \mathcal{D}_q,\,(i,j)\in\theta\}$ denote the subset of matched tracks and $\mathcal{T}_q \setminus \mathcal{I}(\theta)$ its complement of missed tracks (Fig.~\ref{fig:jpda_cluster}(b)). Assigning each missed track in $\mathcal{T}_q \setminus \mathcal{I}(\theta)$ its missed-detection prior weight $(1 - P_D P_G)$, the normalized joint-event probabilities $\pi(\theta)$ and resulting marginal association weights $(\beta_{ij}, \beta_{i,0})$ are~\cite{barshalom1995}:
\begin{equation}
\begin{aligned}
    \tilde{w}(\theta) &= \left(\prod_{(i,j)\in\theta} w_{ij}\right)\left(\prod_{i \in \mathcal{T}_q \setminus \mathcal{I}(\theta)} (1 - P_D P_G)\right), \\
    \pi(\theta) &= \frac{\tilde{w}(\theta)}{Z_q}, \qquad Z_q = \sum_{\theta' \in \Theta_q} \tilde{w}(\theta'),
\end{aligned}
\label{eq:jpda_event}
\end{equation}
\begin{equation}
    \beta_{ij} = \sum_{\theta \in \Theta_q:\,(i,j)\in\theta} \pi(\theta), \qquad \beta_{i,0} = 1 - \sum_{j \in \mathcal{G}_i} \beta_{ij},
    \label{eq:jpda_marginals}
\end{equation}
where $\mathcal{G}_i$ is the validated measurement set for track $i$. Thus, $\beta_{ij}$ sums $\pi(\theta)$ over all feasible events pairing track $i$ with detection $j$, while $\beta_{i,0}$ gives track $i$'s marginal missed-detection weight. As shown in Fig.~\ref{fig:jpda_cluster}(c), the resulting marginal weight matrix $[\beta_{ij}]$ serves two complementary downstream purposes:
\begin{enumerate}
    \item \emph{Soft KF State Update:} With Kalman gain $\mathbf{K}_i = \mathbf{P}_i(t\mid t-1)\mathbf{H}^\top\mathbf{S}_i(t)^{-1}$ and weighted innovation $\bar{\mathbf{y}}_i = \sum_{j\in\mathcal{G}_i}\beta_{ij}\mathbf{y}_{ij}$, the JPDA posterior state and covariance update incorporates spread-of-the-means covariance inflation~\cite{barshalom1995,fortmann1983}:
    \begin{equation}
    \begin{aligned}
        \mathbf{x}_i(t\mid t) &= \mathbf{x}_i(t\mid t-1) + \mathbf{K}_i\,\bar{\mathbf{y}}_i, \\
        \mathbf{P}_i^{\text{obs}} &= (\mathbf{I}_4 - \mathbf{K}_i\mathbf{H})\,\mathbf{P}_i(t\mid t-1), \\
        \tilde{\mathbf{P}}_i &= \mathbf{K}_i\!\left(\sum_{j\in\mathcal{G}_i}\beta_{ij}\mathbf{y}_{ij}\mathbf{y}_{ij}^\top - \bar{\mathbf{y}}_i\bar{\mathbf{y}}_i^\top\right)\!\mathbf{K}_i^\top, \\
        \mathbf{P}_i(t\mid t) &= \beta_{i,0}\mathbf{P}_i(t\mid t-1) + (1\!-\!\beta_{i,0})\mathbf{P}_i^{\text{obs}} + \tilde{\mathbf{P}}_i.
    \end{aligned}
    \label{eq:jpda_update}
    \end{equation}
    Derived via Gaussian-mixture moment matching, Eq.~\eqref{eq:jpda_update} improves association reliability in cluttered and closely spaced vessel scenes through two mechanisms: weighting all gated innovations via $\beta_{ij}$ avoids abrupt velocity jumps caused by brittle single-box hard switching, while the spread-of-the-means term $\tilde{\mathbf{P}}_i$ vanishes when a single unambiguous detection dominates (reducing to a standard Kalman update), yet automatically enlarges $\mathbf{P}_i(t\mid t)$ under multi-candidate ambiguity so the filter avoids overconfidence and maintains an appropriately wide Mahalanobis gate on the next scan.
    \item \emph{Discrete ID Assignment:} Independently of the soft kinematic update, a Hungarian assignment~\cite{kuhn1955} maximizes $\sum \beta_{ij}$ subject to $\beta_{ij} \ge \beta_{\min}$ to extract unique discrete one-to-one ID correspondences $(i, j^*)$, rejecting weak ambiguous links ($\beta_{ij} < \beta_{\min}$) as misses. These discrete matches govern three operations that strictly require a single observation per track: bounding-box size $(w_i, h_i)$ exponential smoothing, selecting the hit versus miss branch for cumulative track-merit updates (Section~\ref{sec:sprt_jipda}), and confirmed-only online sample mining (Section~\ref{sec:sample_mining}).
\end{enumerate}

% ------------------------------------------------------------------------------
\subsection{Cumulative Track-Merit Management and Visual-Gated Coasting}
\label{sec:sprt_jipda}

To distinguish persistent genuine vessels from transient shoreline and multipath clutter without ad-hoc $M/N$ counters, each track transitions between two lifecycle states: a \emph{tentative} track (newly initialized from an unclaimed Pass-1 detection while still accumulating supporting evidence) and a \emph{confirmed} track (verified as a true target and included in the output trajectories). Each track $i$ maintains a bounded cumulative track-merit score $M_i(t) \in [M_{\min}, M_{\max}]$, initialized to zero at track birth.
By accumulating joint association and visual evidence across scans, cumulative track merit $M_i(t)$ confirms unstable tentative trajectories, gates kinematic coasting, and prunes transient clutter.

\subsubsection{Observation Update vs.\ Predicted-Box Visual Verification}
On each scan $t$, $M_i(t)$ is updated recursively and clamped to $[M_{\min}, M_{\max}]$ according to whether track $i$ received a discrete match:
\begin{equation}
\begin{aligned}
    M_i(t) &= \operatorname{clip}\!\Big(M_i(t-1) + \Delta M_i(t),\; M_{\min},\; M_{\max}\Big), \\
    \Delta M_i(t) &=
    \begin{cases}
        \Delta M_i^{\text{obs}}, & \text{if } i \text{ matches } j^*, \\
        \Delta M_i^{\text{miss}}, & \text{otherwise,}
    \end{cases}
\end{aligned}
\label{eq:merit_recursion}
\end{equation}
where $\operatorname{clip}(x, a, b) = \min(\max(x, a), b)$, and the hit increment $\Delta M_i^{\text{obs}}$ and miss decrement $\Delta M_i^{\text{miss}}$ are computed as follows:
\begin{itemize}
    \item \textbf{Matched observation hit $(i, j^*)$}:
    \begin{equation}
        \Delta M_i^{\text{obs}} = w_{\text{obs}}\,\beta_{ij^*} + w_{\text{sim}}\,\big(s_{ij^*} - \tau_{\text{obs}}\big),
        \label{eq:sprt_obs}
    \end{equation}
    where $w_{\text{obs}}, w_{\text{sim}} > 0$ weight association certainty and appearance quality relative to the strict observation entrance baseline $\tau_{\text{obs}}$. Unstable clutter detections with low frame-to-frame similarity ($s_{ij^*} < \tau_{\text{obs}}$) accumulate little or negative merit and fail to confirm.

    \item \textbf{Unmatched scan (miss) with predicted-box visual verification}: When track $i$ misses detection on scan $t$, we project its Kalman-predicted bounding box $\hat{b}_i(t)$, which is centered at $(\hat{x}_i(t), \hat{y}_i(t)) = \mathbf{H}\mathbf{x}_i(t\mid t-1)$ with track $i$'s last smoothed extent $(w_i, h_i)$, onto the adapted feature map $\mathbf{Z}_t$, pool its interior features via Eq.~\eqref{eq:gaussian_pool}, and compute the predicted-box visual similarity:
    \begin{equation}
        s_i^{\text{pred}}(t) = \big\langle \mathbf{p}_i,\; \operatorname{Pool}_5\big(\mathbf{Z}_t,\, \hat{b}_i(t)\big) \big\rangle,
        \label{eq:pred_box_sim}
    \end{equation}
    where $\operatorname{Pool}_5(\mathbf{Z}_t, \hat{b}_i(t))$ denotes the $5\times 5$ center-weighted Gaussian-pooled appearance descriptor (Eq.~\eqref{eq:gaussian_pool}) extracted from the adapted feature map $\mathbf{Z}_t$ inside the Kalman-predicted bounding box $\hat{b}_i(t)$. This directly checks whether the radar echo of track $i$ is still visually present inside the predicted region. Defining the visual retention offset $\phi_i(t) = w_{\text{hold}}\max\!\big(0,\, s_i^{\text{pred}}(t) - \tau_{\text{hold}}\big)$, the miss merit decay follows
    \begin{equation}
        \Delta M_i^{\text{miss}} =
        \begin{cases}
            -\delta_{\text{tent}}, & \text{tentative,} \\
            \min\big(-\delta_{\min},\, -\delta_{\text{miss}}\!+\!\phi_i(t)\big), & \text{confirmed,}
        \end{cases}
        \label{eq:sprt_miss}
    \end{equation}
    where $\delta_{\text{tent}}$ penalizes tentative misses, $\delta_{\text{miss}}$ is the base confirmed miss penalty, and $(w_{\text{hold}},\allowbreak \tau_{\text{hold}},\allowbreak \delta_{\min})$ slow decay down to $-\delta_{\min} < 0$ whenever the predicted box still exhibits strong target similarity ($s_i^{\text{pred}} \ge \tau_{\text{hold}}$). Specifically, Eq.~\eqref{eq:sprt_miss} distinguishes three physical cases: (i)~\emph{tentative miss}, applying a fixed penalty $-\delta_{\text{tent}}$ so isolated single-frame clutter falls below $M_{\text{del}}^{\text{tent}}$ and is pruned immediately on its first missed scan; (ii)~\emph{confirmed miss without visual echo support} ($s_i^{\text{pred}}(t) \le \tau_{\text{hold}}$, giving $\phi_i(t) = 0$), applying full decay $-\delta_{\text{miss}}$ so departed vessels or drifted tracks terminate promptly; and (iii)~\emph{confirmed miss with persistent visual echo} ($s_i^{\text{pred}}(t) > \tau_{\text{hold}}$, giving $\phi_i(t) > 0$), where $\phi_i(t)$ softens decay down to the strict ceiling $-\delta_{\min} < 0$, sustaining confirmed trajectories across bridge occlusions or weak-echo fading while still guaranteeing that no unmatched clutter or exited vessel can persist indefinitely.
\end{itemize}

\subsubsection{Symmetric Track-Merit Lifecycle and Visual-Gated Coasting}
Track management reduces to four simple, symmetric rules:
\begin{itemize}
    \item \textbf{Birth}: Unclaimed Pass-1 boxes separated from all active tracks by at least one feature stride $s_g$ initialize tentative tracks with zero initial merit.
    \item \textbf{Confirmation}: A tentative track becomes confirmed once $M_i(t) \ge M_{\text{conf}}$, registering slots $(i, N_{\max}+i)$ for online contrastive learning and outputting its trajectory including pre-confirmation observations.
    \item \textbf{Deletion}: A tentative track is deleted immediately if out-of-bounds (OOB) or $M_i(t) < M_{\text{del}}^{\text{tent}}$ (with $-\delta_{\text{tent}} < M_{\text{del}}^{\text{tent}} < 0$, pruning isolated single-frame clutter after one miss). A confirmed track is deleted symmetrically if OOB or $M_i(t) < -M_{\text{conf}}$, releasing slots $(i, N_{\max}+i)$.
    \item \textbf{Visual-Gated KF Coasting}: An unmatched confirmed track outputs its Kalman-predicted box $\hat{b}_i(t)$ if and only if both sufficient cumulative merit and predicted-box visual verification hold using the same thresholds $M_{\text{conf}}$ and $\tau_{\text{hold}}$:
    \begin{equation}
        M_i(t) \ge M_{\text{conf}} \quad \wedge \quad s_i^{\text{pred}}(t) \ge \tau_{\text{hold}}.
        \label{eq:visual_coast}
    \end{equation}
    Otherwise the track remains silent without outputting false positives.
\end{itemize}

% ------------------------------------------------------------------------------
\subsection{Local Zoom-In Re-Detection for Missed Small Targets (Pass-2)}
\label{sec:point_pass2}

In panoramic VLM inference, spatial token merging groups adjacent $2\times 2$ vision patches into coarse language-model tokens of physical width $2 s_g$ (Table~\ref{tab:wetracker_hparams}). Consequently, weak small vessels smaller than one merged token can suffer multi-frame Pass-1 dropouts even when their grayscale echoes remain coherent in raw pixels and inside $\mathbf{Z}_t$.

Rather than designing a separate post-processing tracker branch with extra hand-tuned acceptance thresholds, WeTracker embeds local zoom-in re-detection as a lightweight measurement-augmentation step immediately before JPDA association:
\begin{enumerate}
    \item \textbf{Physical Sub-Token Trigger}: Prior to JPDA association on scan $t$, we inspect each confirmed track $i$ whose physical box extent falls within one merged VLM visual token ($\max(w_i, h_i) \le 2 s_g$). If no Pass-1 detection in $\mathcal{D}_t^{(1)}$ lies inside track $i$'s existing validation gate (Eq.~\eqref{eq:jpda_gate}) for $k_i \ge k_{\text{p2}}$ consecutive scans (where $k_i = t - t_i^{\text{last}}$ counts consecutive scans elapsed since track $i$'s last matched observation as in Eq.~\eqref{eq:jpda_gate}, and $k_{\text{p2}}$ is the minimum consecutive-miss threshold in Table~\ref{tab:wetracker_hparams} preventing single-frame flicker from triggering redundant VLM queries) while predicted-box visual verification still holds ($s_i^{\text{pred}}(t) \ge \tau_{\text{hold}}$), Pass-2 is triggered for track $i$.
    \item \textbf{Point-Centered Local Zoom-In Query and Unified JPDA Fusion}: We crop a square raw radar patch of size $W_{\text{crop}} \times W_{\text{crop}}$ centered at track $i$'s Kalman-predicted position $(\hat{x}_i(t), \hat{y}_i(t))$, bicubically upsample it by scale $\eta_{\text{zoom}}$, and re-query the identical frozen VLM with the exact same text prompt. Returned boxes mapped back to image coordinates are retained in $\mathcal{D}_t^{(2)}$ \emph{only} if they fall inside track $i$'s existing Kalman validation gate (Eq.~\eqref{eq:jpda_gate}) and are restricted from initiating new tracks. The merged set $\mathcal{D}_t = \mathcal{D}_t^{(1)} \cup \mathcal{D}_t^{(2)}$ is then processed identically by the single Visual-Kinematic JPDA and track-merit update.
\end{enumerate}

Table~\ref{tab:wetracker_hparams} lists all hyperparameters of WeTracker, and Algorithm~\ref{alg:wetracker} outlines the complete scan-by-scan loop.

\begin{table*}[!t]
    \centering
    \caption{Hyperparameter Configuration of WeTracker}
    \label{tab:wetracker_hparams}
    \scriptsize
    \setlength{\tabcolsep}{2.2pt}
    \renewcommand{\arraystretch}{1.15}
    \resizebox{\textwidth}{!}{%
    \begin{tabular}{@{}llc@{\hspace{5pt}}llc@{}}
        \toprule
        \textbf{Module} & \textbf{Online Adaptation Parameter} & \textbf{Value} & \textbf{Module} & \textbf{Tracking \& Zoom-In Parameter} & \textbf{Value} \\
        \midrule
        Backbone & \texttt{ViT-L5} $C$ / $s_g$ / $\varepsilon$ & $1024$ / $16\text{ px}$ / $10^{-8}$ & CV-KF & $(q_p, q_v)$ / $r_m$ / $p_{0,v}$ & $(1.0, 0.25)$ / $25.0$ / $16.0$ \\
        Adapter & $C\!\to\!D_h\!\to\!D_r$ / $p_{\text{drop}}$ / $\alpha$ & $1024\!\to\!64\!\to\!128$ / $0.15$ / $0.20$ & Gate & $(R_{\text{euc}}, \delta_R, R_{\max})$ / $\gamma$ ($P_G$) & $(45, 10, 95)\text{ px}$ / $9.21$ ($0.99$) \\
        Loss & CosFace $(s, m)$ / VICReg $(\lambda_{\text{vic}}, \beta_{\text{cov}}, N_u, \varepsilon_{\text{vic}})$ & $(32, 0.20)$ / $(1.5, 0.10, 256, 10^{-4})$ & JPDA & $(P_D, \tilde{\lambda}_c)$ / $\kappa$ / $\beta_{\min}$ & $(0.85, 5.0\!\times\!10^{-3})$ / $6.0$ / $0.25$ \\
        Pos.\ Buf. & $\sigma$ / $n_{\text{anc}}$ / $L_{\text{pos}}$ & $0.45$ / $4\times$ / $5$ scans & Merit & $[M_{\min}, M_{\max}]$ / $\pm M_{\text{conf}}$ / $M_{\text{del}}^{\text{tent}}$ & $[-8.0, 16.0]$ / $\pm 4.8$ / $-0.65$ \\
        Neg.\ Buf. & $N_{\max}$ / $(r_{\text{ring}}, k_{\text{neg}}, L_{\text{neg}})$ & $50$ / $(3\text{ cells}, 3, 4\text{ scans})$ & Updates & $(w_{\text{obs}}, w_{\text{sim}}, \tau_{\text{obs}})$ / $(\delta_{\text{tent}}, \delta_{\text{miss}})$ & $(1.0, 2.0, 0.85)$ / $(0.70, 1.00)$ \\
        Optim. & $B$ (Tgt:BG) / $(T_{\text{init}}, T_{\text{on}})$ / $\text{lr}_{\text{init/on}}$ & $100$ ($85{:}15$) / $(180, 25)$ / $(3.0, 1.5)\!\times\!10^{-3}$ & Hold & $(w_{\text{hold}}, \tau_{\text{hold}}, \delta_{\min})$ & $(3.5, 0.70, 0.25)$ \\
        Proto. & Weighted-mean weight $\rho$ & $0.65$ & Zoom-In & $k_{\text{p2}}$ / $W_{\text{crop}}$ / $\eta_{\text{zoom}}$ & $2$ / $192\text{ px}$ / $2\times$ \\
        \bottomrule
        \multicolumn{6}{@{}l@{}}{\scriptsize Note: \texttt{Tgt:BG} denotes the target-to-background sample ratio within each mini-batch $B$, and $\text{lr}_{\text{init/on}}$ denotes the initial and per-scan online AdamW learning rates.}
    \end{tabular}}
\end{table*}

\begin{algorithm}[!t]
\caption{WeTracker}
\label{alg:wetracker}
\footnotesize
\begin{algorithmic}[1]
\Require Radar sequence $\{I_t\}_{t=0}^{T-1}$, frozen VLM $\mathcal{V}$, hyperparameters in Table~\ref{tab:wetracker_hparams}.
\Ensure Confirmed tracks $\{\mathcal{T}_t\}_{t=0}^{T-1}$ (boxes, IDs, observation/coast states).
\State \algbox{0}{Initialize feature adapter $g_\theta$, track table $\mathcal{T} \leftarrow \emptyset$, frozen buffers $\mathcal{P}_i, \mathcal{N}_i \leftarrow \emptyset$.}
\ForV{f0}{0}{$t = 0, 1, \dots, T-1$}
    \State \algbox{1}{$(\mathcal{D}_t^{(1)}, \mathbf{F}_t) \leftarrow \mathcal{V}(I_t)$ (\emph{single forward inference, Pass-1}).}
    \State \algbox{1}{Compute $\mathbf{Z}_t \leftarrow g_\theta(\mathbf{F}_t)$ via Eqs.~\eqref{eq:residual_branch}--\eqref{eq:concat_adapter} (raw $\mathbf{F}_t$ before first training).}
    \State \algbox{1}{Predict $(\mathbf{x}_i(t|t-1), \mathbf{P}_i(t|t-1), \mathbf{S}_i(t))$ for all $i \in \mathcal{T}$ via Eq.~\eqref{eq:kf_predict}.}
    \Statex \hspace*{\algindlen}\algbox{1}{\textit{// 1. Local Zoom-In Re-Detection for Missed Small Targets (Pass-2)}}
    \State $\mathcal{D}_t^{(2)} \leftarrow \emptyset$
    \ForV{f1}{1}{each confirmed track $i \in \mathcal{T}$ with $\max(w_i, h_i) \le 2 s_g$}
        \IfV{if1}{2}{no box in $\mathcal{D}_t^{(1)}$ passes Eq.~\eqref{eq:jpda_gate}, $k_i \ge k_{\text{p2}}$, and $s_i^{\text{pred}}(t) \ge \tau_{\text{hold}}$ (Eq.~\eqref{eq:pred_box_sim})}
            \State \algbox{3}{Crop $W_{\text{crop}}{\times}W_{\text{crop}}$ @ $(\hat{x}_i, \hat{y}_i)$, resize $\eta_{\text{zoom}}\times$, query frozen $\mathcal{V}$.}
            \State \algbox{3}{Append detections passing Eq.~\eqref{eq:jpda_gate} to $\mathcal{D}_t^{(2)}$ (no new tracks).}
        \EndIfV{if1}
    \EndForV{f1}
    \Statex \hspace*{\algindlen}\algbox{1}{\textit{// 2. Unified Visual-Kinematic JPDA Association}}
    \State Set $\mathcal{D}_t \leftarrow \mathcal{D}_t^{(1)} \cup \mathcal{D}_t^{(2)}$.
    \State \algbox{1}{Gate pairs $(i, j)$ via Eq.~\eqref{eq:jpda_gate}; compute $s_{ij}$ (Eq.~\eqref{eq:box_sim}) and $w_{ij}$ (Eq.~\eqref{eq:vk_weight}).}
    \State \algbox{1}{Partition into connected clusters $\mathcal{C}_q$; compute weights $\beta_{ij}, \beta_{i,0}$ (Eqs.~\eqref{eq:jpda_event}--\eqref{eq:jpda_marginals}).}
    \State \algbox{1}{Apply soft JPDA update (Eq.~\eqref{eq:jpda_update}); extract discrete matches $\mathcal{M}_t$ ($\beta_{ij} \ge \beta_{\min}$).}
    \Statex \hspace*{\algindlen}\algbox{1}{\textit{// 3. Cumulative Track-Merit, Birth, Visual-Gated Coasting \& Deletion}}
    \ForV{f2}{1}{each track $i \in \mathcal{T}$}
        \State \algbox{2}{Update $M_i(t)$ via Eq.~\eqref{eq:merit_recursion} with Eq.~\eqref{eq:sprt_obs} if $i \in \mathcal{M}_t$, else via Eqs.~\eqref{eq:pred_box_sim}--\eqref{eq:sprt_miss}.}
        \State \algbox{2}{Confirm tentative $i$ if $M_i(t) \ge M_{\text{conf}}$; output predicted box $\hat{b}_i(t)$ if unmatched confirmed and Eq.~\eqref{eq:visual_coast} holds.}
        \State \algbox{2}{Delete $i$ (release slots) if OOB, $M_i < M_{\text{del}}^{\text{tent}}$ (tentative), or $M_i < -M_{\text{conf}}$ (confirmed).}
    \EndForV{f2}
    \State \algbox{1}{Initialize tentative tracks ($M=0$) from unclaimed Pass-1 boxes in $\mathcal{D}_t^{(1)}$.}
    \Statex \hspace*{\algindlen}\algbox{1}{\textit{// 4. Confirmed-Only Sample Mining, Online Adaptation \& Prototype Update}}
    \ForV{f3}{1}{each confirmed track $i \in \mathcal{M}_t$}
        \State \algbox{2}{Mine interior positives (Eqs.~\eqref{eq:bilinear_norm}--\eqref{eq:gaussian_pool}) to $\mathcal{P}_i$ and tight-ring negatives (Eqs.~\eqref{eq:ring_valid}--\eqref{eq:ring_nms}) to $\mathcal{N}_i$.}
    \EndForV{f3}
    \State \algbox{1}{Update $g_\theta$ (Eqs.~\eqref{eq:cosface}--\eqref{eq:total_loss}); refresh weighted-mean prototypes $\mathbf{p}_i$ (Eq.~\eqref{eq:proto_refresh}).}
\EndForV{f0}
\end{algorithmic}
\end{algorithm}

% ==============================================================================
% SECTION IV: EXPERIMENTS AND DISCUSSION
% ==============================================================================
\section{Experiments and Discussion}
\label{sec:experiments}

We evaluate zero-shot WeTracker against classical radar filters, modern deep multi-object trackers, and the offline VSFM tracker SAM 3 PCS on real-world inland VTS radar imagery under CLEAR MOT and identity F1-score (IDF1) evaluation.

% ------------------------------------------------------------------------------
\subsection{Zhicheng VTS Radar Benchmark, Baselines, and Evaluation Metrics}
\label{sec:exp_setup}

\subsubsection{Real-World Zhicheng VTS Radar Benchmark}
The experimental data originate from the \texttt{Zhicheng} marine radar dataset~\cite{zhou2019mkcf}, collected on August~8, 2013, using a shore-based X-band VTS radar ($9.4\text{ GHz}$, $0.95^\circ$ beam width, $24\text{ rpm}$ / $\sim 2.5\text{ s}$ scan period, $3.75\text{ m}$ range resolution) deployed along the bank of the Yangtze River overlooking the Zhicheng Yangtze River Bridge in China. We evaluate on a representative bridge-surveillance sequence comprising 114 consecutive polar range-azimuth frames (Frames~1--114, formatted to $2048\times 600$ near-range cells covering the main fairway and bridge zone). Multi-source expert-verified ground truth comprises 17 targets and 1,800 visible ground-truth instances (plus 27 occluded ignore instances): 8 moving vessels (\texttt{T1}--\texttt{T8}, $G_v = 790$ visible instances) and 9 stationary navigational buoys (\texttt{B1}--\texttt{B9}, $G_b = 1{,}010$ visible instances). This sequence encapsulates four challenging inland radar conditions: (1)~bridge crossings by \texttt{T3} and \texttt{T5} directly across intense multipath bridge arcs; (2)~a prolonged 22-frame Pass-1 detection dropout (Frames~50--71) on weak small vessel \texttt{T6} ($11.0\times 7.6\text{ px}$); (3)~close-range overtaking, echo merging, and post-overtake separation between slow vessel \texttt{T7} and fast vessel \texttt{T8} (entering at Frame~68) across Frames~86--114; and (4)~severe riverbank/bridge-pier clutter alongside two under-bridge nearshore buoys (\texttt{B8}, \texttt{B9}).

\subsubsection{Baseline Groups}
All evaluated methods operate zero-shot with frozen pretrained weights on identical radar scans, water-ROI filtering, ground-truth annotations, and standard confirmation-export conventions (confirmed tracks output their associated trajectories, matching SAM 3 PCS's 15-frame hotstart buffer and the multi-frame initiation buffers of classical/MOT trackers):
\begin{enumerate}
    \item \textbf{Classical Radar Detection and Filtering} (CA-CFAR + KF-GNN~\cite{finn1968cfar,kalman1960,blackman1999} and CA-CFAR + KF-JPDA~\cite{barshalom1995,fortmann1983}): A 2D square-law CA-CFAR detector calibrated against extended-ship self-masking (guard $20\text{ px}$, training $32\text{ px}$, threshold factor $10.0$, intensity floor $I \ge 100$, minimum 8-connected area $25\text{ px}$, averaging $47.5$ plots/frame), paired with a 4-state CV-KF using clutter-adapted short-coasting gates ($25\text{ px}, \chi^2_{0.95}(2)=5.99, N_{\text{init}}=2, L_{\max}=5$).
    \item \textbf{VLM-Fed Classical and Modern MOT Trackers} (WV + KF-GNN, WV + KF-JPDA, WV + ByteTrack~\cite{zhang2022bytetrack}, WV + OC-SORT~\cite{cao2023ocsort}, WV + BoT-SORT (Raw L5)~\cite{aharon2022botsort}): Feed the exact same zero-shot WeVisOne-VL-4B Pass-1 candidate boxes (\texttt{WV}) into five tracking-by-detection baselines ($N_{\text{init}} = 2$, $L_{\max} = 25$; BoT-SORT incorporates exponential moving average (EMA) cosine costs over frozen \texttt{ViT-L5} features). To examine blind open-loop coasting, we also evaluate WV + KF-JPDA (Coast=5), outputting unmatched Kalman predictions for up to 5 consecutive scans.
    \item \textbf{Video Segmentation Foundation Model (VSFM)} (SAM 3 PCS~\cite{carion2025sam3}): Official zero-shot Promptable Concept Segmentation VSFM tracker with offline video memory (prompt \texttt{"white spots and bright echoes"}, default thresholds $0.50/0.70$, NMS $0.10$, 15-frame hotstart confirmation, identical water ROI).
    \item \textbf{Proposed WeTracker}: Evaluated in both Pass-1 only (WeTracker (Pass-1)) and full unified Pass-2 (WeTracker) configurations using the exact Table~\ref{tab:wetracker_hparams} parameters.
\end{enumerate}

\subsubsection{Evaluation Metrics}
All quantitative comparisons follow CLEAR MOT~\cite{bernardin2008clear} and IDF1~\cite{ristani2016} definitions. On each scan $t$, visible ground-truth targets $g$ and predicted tracks $p$ are paired within Euclidean center radius $d_{\max} = 25\text{ px}$ in two canonical steps: (a)~\emph{identity carry-over}, preserving the previous frame's $(g, p)$ pairing whenever $d(g, p) \le d_{\max}$; and (b)~\emph{minimum-cost Hungarian assignment}~\cite{kuhn1955} over remaining visible pairs within $d_{\max}$. Unmatched predictions within $d_{\max}$ of occluded ignore regions (27 instances) count neither as true positives ($\text{TP}$) nor false positives ($\text{FP}$).

Every remaining unmatched prediction is categorized as either an associated track-drift false positive ($\text{FP}_{\text{trk}}$, belonging to a track mapped to a true target that drifted beyond $25\text{ px}$) or an unassociated clutter ghost frame ($\text{FP}_{\text{ghost}}$, belonging to a spurious track never stably associated with any ground-truth target). Letting $G = 1{,}800$ be total visible ground-truth instances, $\text{FN}$ misses, $\text{SW}$ identity switches, and $\text{FP} = \text{FP}_{\text{trk}} + \text{FP}_{\text{ghost}}$ total false positives, overall Multiple Object Tracking Accuracy (MOTA), F1, and IDF1 penalize all false positives without exception:
\begin{equation}
\begin{aligned}
    \text{MOTA} &= 1 - \frac{\text{FN} + \text{FP}_{\text{trk}} + \text{FP}_{\text{ghost}} + \text{SW}}{G}, \\
    \text{F1} &= \frac{2\,\text{TP}}{2\,\text{TP} + \text{FP}_{\text{trk}} + \text{FP}_{\text{ghost}} + \text{FN}}, \\
    \text{IDF1} &= \frac{2\,\text{IDTP}}{G + \text{TP} + \text{FP}_{\text{trk}} + \text{FP}_{\text{ghost}}},
\end{aligned}
\label{eq:clear_metrics}
\end{equation}
where $\text{IDTP}$ is obtained by global maximum-weight bipartite matching over the cumulative $(\text{GT ID}, \text{track ID})$ co-occurrence matrix~\cite{ristani2016}. Spatial box accuracy over TP pairs is measured via mean IoU (\texttt{mIoU}) and center mean absolute Euclidean error (\texttt{MAE}, in pixels). Category-level moving-vessel metrics (Moving-Vessel MOTA, IDF1, and SW over \texttt{T1}--\texttt{T8}) and buoy accuracy (Buoy MOTA over \texttt{B1}--\texttt{B9}) are reported alongside $\text{FP}_{\text{trk}}$ and $\text{FP}_{\text{ghost}}$ for diagnostic clarity.

% ------------------------------------------------------------------------------
\subsection{Quantitative Comparison on Zhicheng}
\label{sec:exp_zhicheng_main}

\begin{figure*}[!t]
    \centering
    \includegraphics[width=0.92\textwidth]{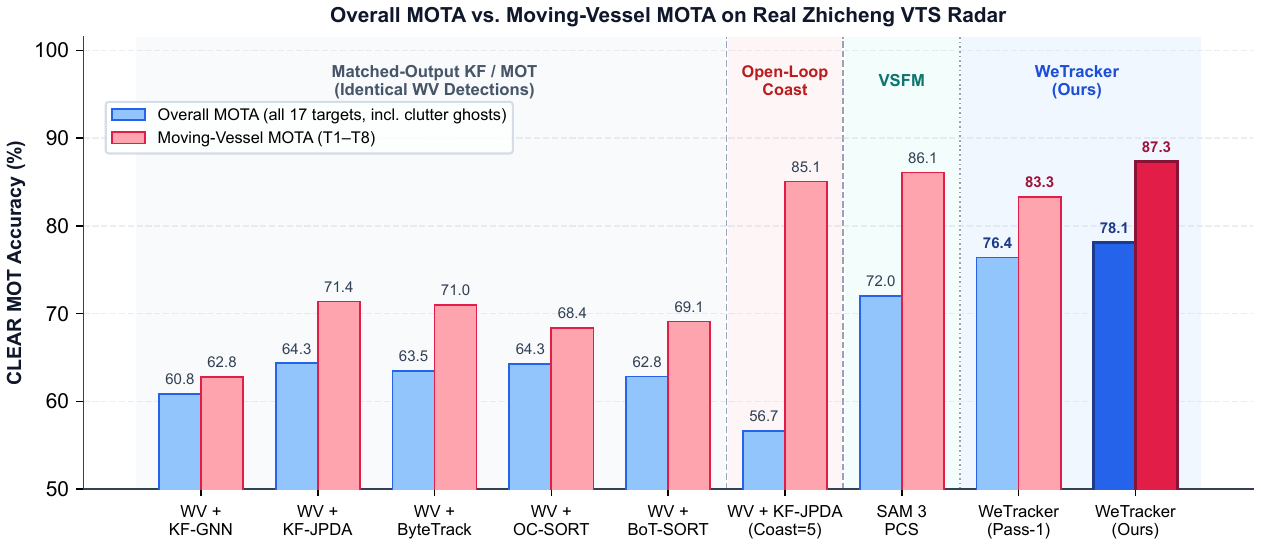}
    \caption{Quantitative CLEAR MOT comparison on real Zhicheng VTS radar (114 frames, 17 targets, 1,800 visible GT, all false positives $\text{FP}_{\text{trk}} + \text{FP}_{\text{ghost}}$ included; classical 2D CA-CFAR baselines at $-139.4\%$ / $-134.4\%$ overall MOTA fall below the vertical axis range and are listed in Table~\ref{tab:zhicheng_main}). Open-loop coasting (WV + KF-JPDA Coast=5) boosts Moving-Vessel MOTA ($85.1\%$) but degrades overall MOTA ($56.7\%$) due to ghost amplification. Zero-shot WeTracker simultaneously achieves the highest overall MOTA ($78.1\%$) and highest Moving-Vessel MOTA ($87.3\%$), outperforming all five identical-box KF/MOT baselines and the offline VSFM tracker SAM 3 PCS.}
    \label{fig:sec4_baselines}
\end{figure*}

Fig.~\ref{fig:sec4_baselines} and Table~\ref{tab:zhicheng_main} present the complete CLEAR MOT comparison across all evaluated zero-shot methods on the Zhicheng VTS radar benchmark.

\begin{table*}[!t]
    \centering
    \caption{CLEAR MOT Quantitative Comparison on Zhicheng Marine Radar Dataset}
    \label{tab:zhicheng_main}
    \scriptsize
    \setlength{\tabcolsep}{2.0pt}
    \renewcommand{\arraystretch}{1.15}
    \resizebox{\textwidth}{!}{%
    \begin{tabular}{@{}lccccccccccl@{}}
        \toprule
        \textbf{Method (Zero-Shot)} & \textbf{MOTA}$\uparrow$ & \textbf{F1}$\uparrow$ & \textbf{IDF1}$\uparrow$ & \textbf{SW}$\downarrow$ & $\textbf{FP}_{\text{t}}\downarrow$ & $\textbf{FP}_{\text{g}}\downarrow$ & \textbf{mIoU}$\uparrow$ & \textbf{MAE}$\downarrow$ & \shortstack{\textbf{Moving-Vessel}\\\textbf{MOTA$\uparrow$/IDF1$\uparrow$(SW$\downarrow$)}} & \shortstack{\textbf{Buoy}\\\textbf{MOTA}$\uparrow$} & \shortstack{\textbf{Key Vessels}\\\textbf{\texttt{T3}/\texttt{T5}/\texttt{T6}/\texttt{T7}/\texttt{T8}(SW)}} \\
        \midrule
        CA-CFAR + KF-GNN~\cite{finn1968cfar,blackman1999} & $-139.39\%$ & $0.4047$ & $0.3150$ & $102$ & $343$ & $3{,}494$ & $0.497$ & $3.30$ & $20.00/0.424(88)$ & $81.88\%$ & $73(6)/66(10)/41(3)/57(3)/47(2)$ \\
        CA-CFAR + KF-JPDA~\cite{finn1968cfar,fortmann1983} & $-134.44\%$ & $0.4087$ & $0.3172$ & $67$ & $300$ & $3{,}488$ & $0.498$ & $3.23$ & $29.75/0.487(53)$ & $\mathbf{82.48\%}$ & $73(7)/66(1)/41(3)/59(1)/47(2)$ \\
        \midrule
        WV + KF-GNN~\cite{blackman1999} & $60.83\%$ & $0.8012$ & $0.6719$ & $47$ & $52$ & $132$ & $0.694$ & $3.44$ & $62.78/0.639(34)$ & $72.38\%$ & $103(5)/52(8)/51(1)/50(2)/25(1)$ \\
        WV + KF-JPDA~\cite{fortmann1983} & $64.33\%$ & $0.8064$ & $0.7797$ & $5$ & $7$ & $157$ & $0.695$ & $3.43$ & $71.39/0.774(5)$ & $74.36\%$ & $103(0)/52(1)/51(1)/62(1)/14(2)$ \\
        WV + ByteTrack~\cite{zhang2022bytetrack} & $63.50\%$ & $0.8024$ & $0.7734$ & $4$ & $19$ & $160$ & $0.695$ & $3.47$ & $71.01/0.797(3)$ & $73.47\%$ & $103(0)/52(1)/51(0)/59(1)/16(1)$ \\
        WV + OC-SORT~\cite{cao2023ocsort} & $64.28\%$ & $0.8062$ & $0.7831$ & $5$ & $29$ & $136$ & $0.695$ & $3.43$ & $68.35/0.769(3)$ & $74.55\%$ & $103(0)/52(1)/51(0)/60(1)/16(1)$ \\
        WV + BoT-SORT (Raw L5)~\cite{aharon2022botsort} & $62.83\%$ & $0.8002$ & $0.7429$ & $7$ & $43$ & $145$ & $0.695$ & $3.47$ & $69.11/0.788(3)$ & $72.28\%$ & $103(0)/52(1)/51(0)/59(1)/16(1)$ \\
        \midrule
        WV + KF-JPDA (Coast=5)~\cite{fortmann1983} & $56.67\%$ & $0.7916$ & $0.7475$ & $5$ & $30$ & $417$ & $0.680$ & $3.68$ & $85.06/0.816(5)$ & $75.74\%$ & $\mathbf{109(0)}/73(1)/90(1)/\mathbf{67(1)}/23(2)$ \\
        \midrule
        SAM 3 PCS~\cite{carion2025sam3} & $72.00\%$ & $0.8545$ & $0.8360$ & $\mathbf{1}$ & $24$ & $156$ & $\mathbf{0.731}$ & $\mathbf{2.61}$ & $86.08/0.886(\mathbf{1})$ & $76.44\%$ & $107(0)/\mathbf{82(1)}/\mathbf{111(0)}/59(0)/0(0)$ \\
        \midrule
        WeTracker (Pass-1) & $76.39\%$ & $0.8720$ & $0.8490$ & $3$ & $5$ & $\mathbf{55}$ & $0.687$ & $3.53$ & $83.29/0.860(3)$ & $76.44\%$ & $107(0)/77(0)/66(1)/40(1)/35(1)$ \\
        \textbf{WeTracker (Ours)} & $\mathbf{78.11\%}$ & $\mathbf{0.8821}$ & $\mathbf{0.8725}$ & $2$ & $\mathbf{2}$ & $57$ & $0.685$ & $3.42$ & $\mathbf{87.34}/\mathbf{0.913}(2)$ & $76.53\%$ & $107(0)/80(0)/87(0)/39(1)/\mathbf{40(1)}$ \\
        \bottomrule
        \multicolumn{12}{@{}p{1.06\textwidth}@{}}{\scriptsize Note: All methods run 100\% zero-shot on identical \texttt{Zhicheng} imagery ($G=1{,}800$ visible GT: $G_v=790$ vessels, $G_b=1{,}010$ buoys). \texttt{WV} denotes zero-shot WeVisOne-VL-4B~\cite{liang2026wevisone}; $\text{FP}_{\text{t}}/\text{FP}_{\text{g}}$ denote $\text{FP}_{\text{trk}}/\text{FP}_{\text{ghost}}$; \texttt{MAE} in pixels; Moving-Vessel MOTA (\texttt{T1}--\texttt{T8}) in \%.}
    \end{tabular}}
\end{table*}

Five key findings emerge from Fig.~\ref{fig:sec4_baselines} and Table~\ref{tab:zhicheng_main}:
\begin{enumerate}
    \item \textbf{VLM semantic perception eliminates classical CFAR clutter collapse}: Even with extended-target guard calibration and short-coasting clutter gates, intensity-only 2D CA-CFAR floods inland shorelines and bridge piers with $3{,}488\text{--}3{,}494$ clutter ghost frames, driving overall MOTA deep into negative territory ($-139.39\%$ and $-134.44\%$) with $67\text{--}102$ switches. Replacing CA-CFAR with zero-shot WeVisOne-VL (\texttt{WV}) under identical KF-GNN/KF-JPDA backends cuts $\text{FP}_{\text{ghost}}$ by $95.5\%\text{--}96.2\%$ (to $132\text{--}157$) and lifts overall MOTA to $60.83\%\text{--}64.33\%$.
    \item \textbf{Matched-output MOT plateaus while blind coasting amplifies ghosts}: Given identical \texttt{WV} boxes, all five standard KF/MOT baselines plateau at $60.83\%\text{--}64.33\%$ overall MOTA ($62.78\%\text{--}71.39\%$ Moving-Vessel MOTA) because they drop \texttt{T5} ($52/108$) and \texttt{T6} ($51/114$) during Pass-1 dropouts. Enabling 5-frame open-loop coasting in WV + KF-JPDA (Coast=5) raises Moving-Vessel MOTA to $85.06\%$, but inflates clutter ghosts $2.7\times$ ($157 \to 417$) and \emph{degrades} overall MOTA by $-7.66\%$ (to $56.67\%$).
    \item \textbf{Online contrastive adaptation and cumulative track-merit management break the recall-vs.-clutter trade-off}: Even using Pass-1 detections alone, WeTracker (Pass-1) slashes $\text{FP}_{\text{ghost}}$ to just $55$ ($-65.0\%$ vs.\ WV + KF-JPDA) and $\text{FP}_{\text{trk}}$ to $5$, jumping $+12.06\%$ in overall MOTA ($64.33\% \to 76.39\%$) and $+11.90\%$ in Moving-Vessel MOTA ($71.39\% \to 83.29\%$), already surpassing offline SAM 3 PCS ($72.00\%$) by $+4.39\%$.
    \item \textbf{Unified Local Zoom-In Pass-2 elevates WeTracker ahead of SAM 3 PCS on the majority of metrics}: Adding unified Pass-2 re-detection recovers $+21$ missed frames on \texttt{T6} ($66 \to 87/114$) and eliminates \texttt{T6}'s identity switch ($1 \to 0$) while adding only $+2$ ghost frames ($55 \to 57$). Full zero-shot WeTracker attains the best overall MOTA ($78.11\%$), F1 ($0.8821$), IDF1 ($0.8725$), Moving-Vessel MOTA ($87.34\%$), Moving-Vessel IDF1 ($0.913$), and lowest track-drift $\text{FP}_{\text{trk}}$ ($2$), outperforming the offline VSFM tracker SAM 3 PCS by $+6.11\%$ overall MOTA, and $-63.5\%$ clutter ghosts.
    \item \textbf{Analysis of Identity Switches ($2$ vs.\ $1$) and Box Localization (\texttt{mIoU} / \texttt{MAE}) vs.\ SAM 3 PCS}: First, regarding identity switches, WeTracker achieves $0$ switches across \texttt{T1}--\texttt{T6} and all nine buoys, whereas SAM 3 PCS incurs its single switch on bridge-crossing vessel \texttt{T5} (Frame~65). SAM 3 PCS avoids switches on \texttt{T7}/\texttt{T8} purely because its elevated initiation threshold ($0.70$) fails to initiate overtaking vessel \texttt{T8} altogether ($0/47$), leaving no second track to compete during coalescence. By contrast, WeTracker tracks \texttt{T8} on $40/47$ frames ($85.1\%$); its only two switches occur simultaneously at Frame~107 when \texttt{T7} and \texttt{T8} separate following prolonged single-box merging (Frames~86--101), yet WeTracker still achieves higher overall IDF1 ($0.8725$ vs.\ $0.8360$) and Moving-Vessel IDF1 ($0.913$ vs.\ $0.886$). Second, SAM 3 PCS exhibits higher \texttt{mIoU} ($0.731$ vs.\ $0.685$) and lower \texttt{MAE} ($2.61\text{ px}$ vs.\ $3.42\text{ px}$) for two geometric reasons: (a)~SAM 3 PCS outputs dense pixel-level segmentation masks, yielding tighter bounding boxes on compact echoes, most notably buoys (mean $24.4\times 14.1\text{ px}$, median area ratio $1.15\times$, \texttt{mIoU} $0.815$ vs.\ WeVisOne-VL's $[0, 1000]$ coordinate-quantized text boxes at $25.5\times 15.1\text{ px}$, median area ratio $1.31\times$, \texttt{mIoU} $0.738$, where integer quantization incurs a $\sim 2.05\text{ px}$ horizontal step across $2048\text{ px}$), and sub-pixel mask centroids (\texttt{MAE} $2.61\text{ px}$, whereas evaluating SAM 3 PCS using bounding-box midpoints yields $3.48\text{ px}$, comparable to WeTracker's $3.42\text{ px}$); and (b)~WeTracker's visually verified KF-coasted frames rely on predicted rather than newly segmented bounding boxes, trading modest spatial tightness for substantially higher bridge-crossing recall and overall MOTA.
\end{enumerate}

% ------------------------------------------------------------------------------
\subsection{Ablation Study and Local Zoom-In Re-Detection Analysis}
\label{sec:exp_ablation}

Table~\ref{tab:zhicheng_ablation} isolates each algorithmic component of WeTracker (top block) and compares alternative zero-shot Pass-2 prompting strategies on missed \texttt{T6} frames and empty-water regions (bottom block).

\begin{table*}[!t]
    \centering
    \caption{Component Ablation of WeTracker (Top) and Comparison of Pass-2 Prompting Strategies on Missed \texttt{T6} and Empty-Water Regions (Bottom) on Real Zhicheng VTS Radar}
    \label{tab:zhicheng_ablation}
    \scriptsize
    \setlength{\tabcolsep}{3.2pt}
    \renewcommand{\arraystretch}{1.15}
    \resizebox{\textwidth}{!}{%
    \begin{tabular}{@{}lccccccccc@{}}
        \toprule
        \multicolumn{10}{@{}l}{\textbf{(a) Progressive Component \& Size-Constraint Ablation on Zhicheng}} \\
        \midrule
        \textbf{Variant} & \textbf{MOTA}$\uparrow$ & \textbf{F1}$\uparrow$ & \textbf{IDF1}$\uparrow$ & \textbf{SW}$\downarrow$ & $\textbf{FP}_{\text{t}}\downarrow$ & $\textbf{FP}_{\text{g}}\downarrow$ & \shortstack{\textbf{Moving-Vessel}\\\textbf{MOTA}$\uparrow$} & \textbf{\texttt{T5}/\texttt{T6} (SW)} & \textbf{Pass-2 Calls (Accepted)} \\
        \midrule
        WV + KF-JPDA (No Contrastive, No Track-Merit) & $64.33\%$ & $0.8064$ & $0.7797$ & $5$ & $7$ & $157$ & $71.39\%$ & $52(1)/51(1)$ & $0$ \\
        WeTracker (Default KF, Pass-1 Only) & $76.00\%$ & $0.8706$ & $0.8271$ & $4$ & $11$ & $57$ & $83.29\%$ & $77(1)/62(1)$ & $0$ \\
        WeTracker (Calibrated KF, Pass-1 Only) & $76.39\%$ & $0.8720$ & $0.8490$ & $3$ & $5$ & $\mathbf{55}$ & $83.29\%$ & $77(0)/66(1)$ & $0$ \\
        WeTracker (Pass-2, Unconstrained) & $76.00\%$ & $0.8735$ & $0.8447$ & $\mathbf{1}$ & $19$ & $100$ & $\mathbf{87.85\%}$ & $\mathbf{106(1)}/\mathbf{88(0)}$ & $103\;(79)$ \\
        \textbf{WeTracker (Pass-2, Constrained $\le 2s_g$)} & $\mathbf{78.11\%}$ & $\mathbf{0.8821}$ & $\mathbf{0.8725}$ & $2$ & $\mathbf{2}$ & $57$ & $87.34\%$ & $80(0)/87(0)$ & $\mathbf{20\;(19)}$ \\
        \bottomrule
    \end{tabular}}\\[6pt]
    \setlength{\tabcolsep}{3.8pt}
    \resizebox{\textwidth}{!}{%
    \begin{tabular}{@{}lcccccp{5.6cm}@{}}
        \toprule
        \multicolumn{7}{@{}l}{\textbf{(b) Pass-2 Re-Detection Prompting Strategies on Missed \texttt{T6} and Empty-Water Regions (Frames~50, 55, 58, 63)}} \\
        \midrule
        \textbf{Pass-2 Re-Query Strategy (Frozen 4B)} & \textbf{Input Geometry} & \textbf{Tokens} & \textbf{\texttt{T6} Recall}$\uparrow$ & \textbf{Err.}$\downarrow$ & \textbf{FAR}$\downarrow$ & \textbf{Outcome / Failure Mode} \\
        \midrule
        Full-Frame Text Coordinate Prompt & $2048{\times}600$ ($1.0\times$) & $1{,}216$ & $0/4$ & --- & $0/4$ & Ignores coords; outputs distant vessels \\
        Full-Frame Native \texttt{visual\_prompt} & $2048{\times}600$ ($1.0\times$) & $1{,}216$ & $4/4^\dagger$ & $6.0\text{ px}$ & $4/4$ & Blindly copies input box on empty water \\
        \textbf{Local Zoom-In Crop $192{\times}192$ ($2\times$, Ours)} & $384{\times}384$ ($2.0\times$) & $\mathbf{144}$ & $\mathbf{4/4}$ & $\mathbf{2.1\text{ px}}$ & $\mathbf{0/4}$ & Crisp sub-token localization, zero hallucination \\
        \bottomrule
        \multicolumn{7}{@{}p{0.98\textwidth}@{}}{\scriptsize Note: In~(a), \texttt{Pass-2 Calls (Accepted)} lists total Pass-2 queries and the number accepted by JPDA after gating. In~(b), $^\dagger$native \texttt{visual\_prompt} directly copies the input prompt coordinates as its output even on empty water; \texttt{Err.} is the mean center error (in pixels) on re-detected \texttt{T6} frames, and \texttt{FAR} is the false-alarm rate on empty-water regions across the same four frames.}
    \end{tabular}}
\end{table*}

Four findings stand out from Table~\ref{tab:zhicheng_ablation}:
\begin{enumerate}
    \item \textbf{Cumulative track-merit management and online contrastive adaptation drive the primary gain over standard KF-JPDA}: Comparing rows~1 and~2 of Table~\ref{tab:zhicheng_ablation}(a) under identical default KF covariances and Pass-1 detections, introducing online contrastive adaptation alongside cumulative track-merit management ($M_i(t)$ and predicted-box visual verification $s_i^{\text{pred}}$) eliminates $63.7\%$ of clutter ghosts ($\text{FP}_{\text{g}}: 157 \to 57$) while safely enabling visual-gated coasting that boosts \texttt{T5} recall ($52 \to 77$) and \texttt{T6} recall ($51 \to 62$). This single upgrade raises overall MOTA by $+11.67\%$ ($64.33\% \to 76.00\%$), Moving-Vessel MOTA by $+11.90\%$ ($71.39\% \to 83.29\%$).
    \item \textbf{Radar-calibrated KF stabilizes identity and suppresses drift}: Compared with default high-acceleration MOT covariances ($q_p=12, q_v=10, r_m=16, p_{0,v}=100$, row~2), calibrating $(q_p, q_v, r_m, p_{0,v})$ to vessel inertia (row~3) cuts track-drift $\text{FP}_{\text{trk}}$ by more than half ($11 \to 5$), eliminates \texttt{T5}'s bridge-crossing switch ($1 \to 0$).
    \item \textbf{Why local $2\times$ zoom-in succeeds where full-frame re-prompting fails}: Table~\ref{tab:zhicheng_ablation}(b) shows that passing predicted coordinates in text on the full $2048\times 600$ scan cannot overcome the coarse $32\times 32\text{ px}$ token grid ($0/4$ recall), whereas native full-frame \texttt{visual\_prompt} conditioning blindly echoes back the prompt box even on empty water ($4/4 = 100\%$ false-alarm rate). Cropping a $192\times 192$ patch around the Kalman prediction and zooming in $2\times$ ($144$ tokens) achieves $4/4 = 100\%$ recall on all four missed \texttt{T6} frames (Frames~50, 55, 58, 63) ($2.1\text{ px}$ mean center error) with $0/4 = 0\%$ false alarms on empty-water regions across the same four frames.
    \item \textbf{Why the architectural token-size constraint ($\max(w_i,h_i) \le 2s_g$) is essential}: Comparing rows~4 and~5 of Table~\ref{tab:zhicheng_ablation}(a), removing the $2s_g = 32\text{ px}$ size constraint (row~4 vs.\ row~5) multiplies Pass-2 calls $5.2\times$ ($20 \to 103$, $79$ accepted). Although this recovers additional bridge-zone frames on large vessel \texttt{T5} ($80 \to 106$), it simultaneously revives $23$ large shoreline/multipath clutter boxes, inflating $\text{FP}_{\text{trk}}$ ($2 \to 19$) and $\text{FP}_{\text{ghost}}$ ($57 \to 100$) and reducing overall MOTA by $-2.11\%$ ($78.11\% \to 76.00\%$). Anchoring Pass-2 strictly to the physical token stride $2s_g$ triggers only $20$ calls across 114 scans ($15$ on \texttt{T6} with $14$ accepted, $2/2$ on buoys \texttt{B1}/\texttt{B2}, and only $3/3$ on clutter), maximizing overall MOTA ($78.11\%$) and IDF1 ($0.8725$).
\end{enumerate}

% ------------------------------------------------------------------------------
\subsection{Qualitative Analysis, Computational Cost, and Limitations}
\label{sec:exp_qualitative}

\begin{figure}[!t]
    \centering
    \subfloat[SAM 3 PCS (15f Hotstart): $13/16$ TP, $1$ FP, misses \texttt{T5}]{%
        \includegraphics[width=\columnwidth]{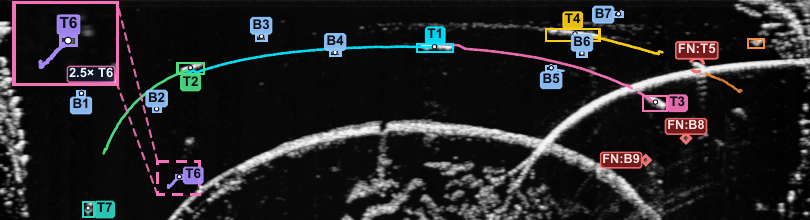}%
        \label{fig:zhicheng_f061_a}%
    }\\[3pt]
    \subfloat[WeTracker (Pass-1 Only): $12/16$ TP, $0$ FP, misses \texttt{T5} and \texttt{T6}]{%
        \includegraphics[width=\columnwidth]{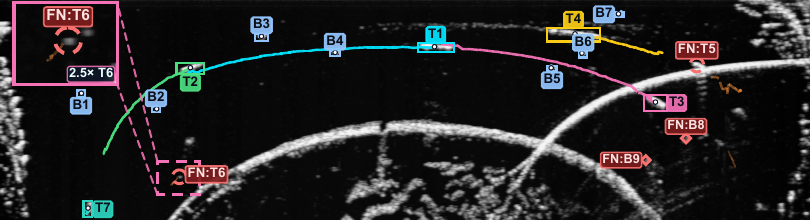}%
        \label{fig:zhicheng_f061_b}%
    }\\[3pt]
    \subfloat[WeTracker (Ours): $14/16$ TP, $0$ FP, recovers \texttt{T6-P2} \& \texttt{T5}]{%
        \includegraphics[width=\columnwidth]{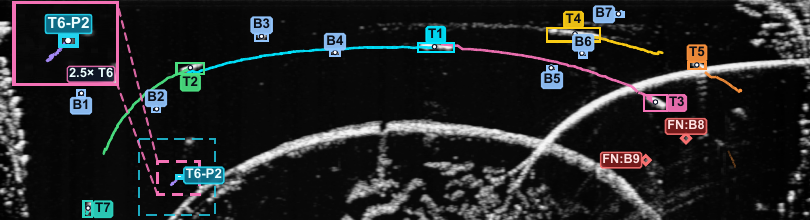}%
        \label{fig:zhicheng_f061_c}%
    }
    \caption{Full-scene tracking comparison on real Zhicheng VTS radar at Frame~61 (midway through small vessel \texttt{T6}'s 22-frame Pass-1 dropout, 16 visible targets: \texttt{T1}--\texttt{T7} and \texttt{B1}--\texttt{B9}) with $2.5\times$ rose-pink zoomed-in insets of \texttt{T6} in the obstacle-free upper-left water area. Solid trajectories denote observations; red circles/diamonds mark missed targets (\texttt{FN}); orange boxes mark clutter \texttt{FP}. (a)~SAM 3 PCS sustains \texttt{T6} via offline video memory, but misses bridge-crossing vessel \texttt{T5} (\texttt{FN:T5}) and outputs a shoreline clutter FP (upper right). (b)~WeTracker (Pass-1) maintains $0$ clutter FPs, but suffers dropouts on sub-token \texttt{T6} (\texttt{FN:T6}) and bridge-crossing \texttt{T5}. (c)~Full WeTracker triggers the dashed cyan $192\times 192$ local zoom-in crop around \texttt{T6}'s Kalman prediction and cleanly recovers \texttt{T6-P2} (cyan box) while sustaining \texttt{T5} across the bridge arc, tracking all 7 moving vessels and all 7 detectable buoys with $0$ FP.}
    \label{fig:zhicheng_f061}
\end{figure}

\subsubsection{Qualitative Inspection on Frame~61}
Fig.~\ref{fig:zhicheng_f061} compares full-scene tracking at Frame~61, midway through small vessel \texttt{T6}'s 22-frame Pass-1 dropout (Frames~50--71) and vessel \texttt{T5}'s bridge crossing. In Fig.~\ref{fig:zhicheng_f061_a}, SAM 3 PCS retains \texttt{T6} via offline memory, yet misses \texttt{T5} on the bright bridge arc (\texttt{FN:T5}) and outputs an orange shoreline clutter FP at upper right ($13/16$ TP, $1$ FP). In Fig.~\ref{fig:zhicheng_f061_b}, WeTracker (Pass-1) outputs $0$ clutter FPs, but loses sub-token \texttt{T6} (visible as a faint grayscale echo inside the $2.5\times$ inset) and \texttt{T5} ($12/16$ TP, $0$ FP). In Fig.~\ref{fig:zhicheng_f061_c}, full WeTracker triggers the dashed cyan $192\times 192$ ($2\times$ zoomed-in) local crop around \texttt{T6}'s prediction, cleanly localizing \texttt{T6-P2} through the unified JPDA step while maintaining \texttt{T5} across the bridge arc, thereby achieving $14/16$ TP ($100\%$ of all 7 active vessels and all 7 detectable buoys) with $0$ FP.

\subsubsection{Computational Cost and Real-Time Feasibility}
Because offline benchmarking caches frozen Pass-1 VLM detections and \texttt{ViT-L5} maps once so that all trackers are evaluated on identical inputs, we separately report the tracking backend latency, the measured VLM frontend inference latency, and a hardware-grounded end-to-end projection for real-time radar deployment:
\begin{itemize}
    \item \textbf{Measured Local Workstation Timings (Apple M6, 24~GB Unified Memory)}: For the tracking backends running on CPU in \texttt{float32}, motion-only baselines (ByteTrack, OC-SORT) take $0.6\text{--}0.8\text{ ms/frame}$, classical KF-GNN, KF-JPDA, and BoT-SORT (Raw L5) take $3.7\text{--}4.2\text{ ms/frame}$, and WeTracker's complete backend (25 online adapter steps, exact cluster JPDA, and track-merit updates) averages $60.9\text{ ms/frame}$ ($< 2.5\%$ of the $2.5\text{ s}$ radar scan period). For the frozen WeVisOne-VL-4B frontend ($\sim 4.4\text{B}$ parameters, $\sim 8.8\text{ GB}$ in \texttt{bfloat16}) running via local Apple MPS (\texttt{eager} attention), full-frame Pass-1 inference ($2048\times 600$, $1{,}216$ visual tokens, averaging $93.2$ generated output tokens across the 114 Zhicheng frames) measures $17.17\text{ s/frame}$ (median $16.65\text{ s}$), while conditional Pass-2 local zoom-in ($384\times 384$, $144$ visual tokens) measures $3.99\text{ s/call}$ across its $20$ invocations ($0.18$ calls/frame, dormant on $82\%$ of frames), averaging $0.70\text{ s/frame}$ across the sequence.
    \item \textbf{End-to-End Latency on NVIDIA GeForce RTX 5090}: On a single discrete workstation GPU such as an NVIDIA GeForce RTX 5090 ($32\text{ GB}$ GDDR7, $1{,}792\text{ GB/s}$ memory bandwidth, $210\text{ TFLOPS}$ dense \texttt{bfloat16} Tensor Core), a roofline estimate for single-stream \texttt{bfloat16} serving places Pass-1 at approximately $0.70\text{--}0.85\text{ s/frame}$ ($\sim 0.15\text{ s}$ for ViT encoding and $\sim 1{,}250$-token prefill, plus $\sim 0.55\text{--}0.65\text{ s}$ for bandwidth-bound autoregressive decoding of $\sim 93$ tokens at $\sim 150\text{--}170\text{ tok/s}$), and further down to $\sim 0.4\text{--}0.5\text{ s/frame}$ under FP8 quantization. Conditional Pass-2 adds approximately $0.20\text{--}0.35\text{ s/call}$ ($\sim 0.05\text{ s/frame}$ averaged across all frames), while WeTracker's lightweight tracking backend requires $< 0.02\text{ s/frame}$ on GPU ($0.06\text{ s/frame}$ on host CPU). The resulting projected end-to-end latency of $\sim 0.8\text{--}0.9\text{ s/frame}$ ($\sim 1.0\text{--}1.2\text{ s}$ on Pass-2 frames) remains comfortably within the $2.5\text{ s}$ ($24\text{ rpm}$) maritime VTS scan period ($< 40\%$ duty cycle), confirming practical real-time deployability without offline VLM retraining.
\end{itemize}

\subsubsection{Remaining Zero-Shot Limitations}
Two bottlenecks remain under strictly zero-shot operation. First, nearshore under-bridge buoys \texttt{B8} and \texttt{B9} embedded inside intense bridge-pier reflections are missed ($0/114$) by both zero-shot WeVisOne-VL and SAM 3 PCS (accounting for $228$ of WeTracker's $333$ remaining misses and capping Buoy MOTA at $76.53\%$). Second, during the tight overtaking coalescence of \texttt{T7} and \texttt{T8} (Frames~86--101), a single merged Pass-1 bounding box temporarily covers both hulls, causing WeTracker's only $2$ switches ($1$ each on \texttt{T7} and \texttt{T8}). Addressing merged-echo multi-target splitting and nearshore pier-clutter priors remains an important direction for future maritime VLM radar tracking.

% ==============================================================================
% SECTION V: CONCLUSION
% ==============================================================================
\section{Conclusion}
\label{sec:conclusion}

Zero-shot vision-language models provide strong single-frame localization for marine radar echoes, yet direct VLM-driven tracking is constrained by category-level feature confusion, clutter-ghost amplification under naive coasting, and panoramic token-stride dropouts on weak small vessels. We proposed WeTracker, a zero-shot probabilistic radar tracking framework operating entirely on frozen VLM weights. By combining online contrastive feature adaptation, radar-calibrated JPDA, cumulative track-merit management with predicted-box visual verification, and unified local zoom-in Pass-2 re-detection for sub-token targets, WeTracker simultaneously suppresses clutter ghosts and preserves weak-target continuity. Evaluated under CLEAR MOT on the real-world Zhicheng inland VTS radar benchmark, zero-shot WeTracker achieves $78.11\%$ MOTA, $0.8821$ F1, $0.8725$ IDF1, and $87.34\%$ Moving-Vessel MOTA with a $60.9\text{ ms/frame}$ tracking backend, surpassing classical CA-CFAR filters, five modern KF/MOT baselines fed identical VLM detections, and the offline video segmentation foundation model SAM 3 PCS.

% ==============================================================================
% REFERENCES (IEEE JOE style with lowercase doi: 10.xxxx/.... via IEEEtranDOI)
% ==============================================================================
\bibliographystyle{IEEEtranDOI}
\bibliography{references}

% ==============================================================================
% AUTHOR BIOGRAPHIES
% ==============================================================================
\begin{IEEEbiographynophoto}{Yi Zhou}
received the B.S. and M.S. degrees in Electronic Engineering from Dalian Maritime University, China, in 2003 and 2006, respectively. In 2012, he obtained a joint Ph.D. degree in Signal Processing from Shanghai Jiao Tong University, China, and the University of Technology of Troyes, France. Since 2013, he has been a lecturer in the Department of Electronic Information Engineering at Dalian Maritime University. During the winter of 2021, he was a visiting researcher with the TSAIL group at Tsinghua University for three months. His research interests include marine radar signal processing and computer vision.
\end{IEEEbiographynophoto}

\begin{IEEEbiographynophoto}{Shuai Sun}
received the B.E. (Hons.) and M.Eng. degrees from the School of Automation, Northwestern Polytechnical University, Xi'an, China, in 2014 and 2017, respectively, and the Ph.D. degree from the School of Engineering, RMIT University, Melbourne, VIC, Australia, in 2021. He is currently an Associate Professor with the Navigation College of Dalian Maritime University, Dalian, China. His research interests include statistical signal processing, Bayesian theory, and applications in marine environment sensing and target tracking.
\end{IEEEbiographynophoto}

\end{document}